%% file: main.tex
\documentclass[11pt]{article}

\usepackage[T1]{fontenc}
\usepackage{lmodern}
\usepackage[scaled=0.88]{sourcecodepro}
\usepackage{microtype}
\usepackage[margin=1.3in]{geometry}
\usepackage{amsmath,amssymb,amsthm}
\usepackage{graphicx}
\usepackage[dvipsnames]{xcolor}
\usepackage[numbers,sort&compress]{natbib}
\usepackage{quantikz}
\usepackage{algorithm}
\usepackage[noend]{algpseudocode}
\usepackage{stmaryrd}
\usepackage{booktabs}
\usepackage{subcaption}
\usepackage[colorlinks,allcolors=blue!50!black]{hyperref}
\usepackage[capitalise,nameinlink]{cleveref}

\theoremstyle{plain}
\newtheorem{theorem}{Theorem}[section]
\newtheorem{lemma}[theorem]{Lemma}
\newtheorem{corollary}[theorem]{Corollary}
\theoremstyle{definition}
\newtheorem{definition}[theorem]{Definition}
\newtheorem{example}[theorem]{Example}
\crefname{definition}{Definition}{Definitions}
\crefname{lemma}{Lemma}{Lemmas}
\crefname{corollary}{Corollary}{Corollaries}
\crefname{example}{Example}{Examples}
\crefname{theorem}{Theorem}{Theorems}
\crefname{figure}{Figure}{Figures}

\makeatletter
\newcommand{\paragraphperiod}[1]{#1.}
\renewcommand{\paragraph}{\@startsection{paragraph}{4}{\z@}%
  {3.25ex \@plus 1ex \@minus .2ex}{-\fontdimen2\font}%
  {\normalfont\normalsize\bfseries\paragraphperiod}}
\makeatother

\newcommand{\Description}[1]{}

\input{macros}

\title{Pauli Abstractions for Quantum Circuits}
\author{\normalsize Aws Albarghouthi\\[2pt]
  \small University of Wisconsin--Madison}
\date{}

\begin{document}
\maketitle

\begin{abstract}
One of the most important problems in quantum computing is ensuring that a quantum computation,
typically represented as a circuit, fits within the confines of a given quantum device, in the
number of qubits it uses and the number of operations it executes. To
optimize quantum circuits, researchers have developed a number of \emph{abstractions} of quantum
circuits, akin to the data-flow analyses that a traditional compiler uses to extract facts that
help simplify a program.

In this paper, we present a new kind of abstraction, which we call a \emph{Pauli abstraction}. The
Pauli abstraction is inspired by the Clifford tableau, which precisely captures the semantics of a
Clifford circuit as a Pauli-string transformer. At the conceptual level, we adapt the Clifford tableau and view it as a set of constraints
that soundly approximate the transition relation of a quantum circuit. At the algorithmic level, we show how
this abstraction helps us reduce $\gT$-counts efficiently and powerfully. At the theoretical level,
we prove that the Pauli abstraction is more precise than traditional linear abstractions, and
incomparable to the most powerful nonlinear abstractions, which approximate the semantics of a
circuit with polynomials. At the empirical level, we demonstrate that our abstraction is significantly faster than the most precise
techniques in the literature, by more than four orders of magnitude on some circuits, with
comparable
optimization quality. We believe that, in addition to optimization, this abstraction can form
the basis of fast circuit verification techniques.
\end{abstract}

\tableofcontents

\section{Introduction}
\label{sec:introduction}
\input{intro}

\section{Overview}
\label{sec:overview}
\input{overview}

\section{Pauli Abstractions}
\label{sec:abstractions}
\input{abstractions}

\section{Phase Folding with the Pauli Abstraction}
\label{sec:phase-folding}
\input{phase-folding}

\section{Handling Control Flow}
\label{sec:control-flow}
\input{control-flow}

\section{Comparison to Other Abstractions}
\label{sec:comparison}
\input{comparison}

\section{Evaluation}
\label{sec:evaluation}
\input{evaluation}

\section{Related Work}
\label{sec:related-work}
\input{relatedwork}

\section{Conclusion}
\label{sec:conclusion}
\input{conclusion}

\section*{Acknowledgments}
This work is supported by NSF Award \#2212232.

\bibliographystyle{plainnat}
\bibliography{references}

\appendix
\section{Verification with Pauli Abstractions}
\label{sec:verification}
\input{appendix}
\end{document}

%% file: macros.tex
\newcommand{\R}{\mathbb{R}}
\newcommand{\Z}{\mathbb{Z}}
\newcommand{\adj}{^{\dagger}}
\newcommand{\tensor}{\otimes}
\newcommand{\Id}{\PI}
\newcommand{\Ops}{\mathcal{M}_n}
\newcommand{\Unitaries}{\mathcal{U}_n}

\newcommand{\PI}{I}
\newcommand{\PX}{X}
\newcommand{\PY}{Y}
\newcommand{\PZ}{Z}
\newcommand{\PauliLetters}{\{\PI,\PX,\PY,\PZ\}}
\newcommand{\Xq}[1]{\PX_{#1}}
\newcommand{\Yq}[1]{\PY_{#1}}
\newcommand{\Zq}[1]{\PZ_{#1}}
\newcommand{\Paulis}{\mathcal{P}_n}

\newcommand{\Cliffords}{\mathcal{C}_n}
\newcommand{\gname}[1]{\mathit{#1}}
\newcommand{\gH}{H}
\newcommand{\gCX}{\gname{CNOT}}
\newcommand{\gS}{S}
\newcommand{\gT}{T}
\newcommand{\gX}{\PX}
\newcommand{\gZ}{\PZ}
\newcommand{\gRz}[2]{\rot{\Zq{#1}}{#2}}
\newcommand{\rot}[2]{R_{#1}(#2)}
\newcommand{\seq}{\mathbin{;}}
\newcommand{\equivp}{\equiv}
\newcommand{\sem}[1]{\llbracket #1 \rrbracket}

\newcommand{\Dom}{\mathbb{D}}
\newcommand{\Cons}{\phi}
\newcommand{\Axes}{\mathcal{A}}
\newcommand{\pmap}[2]{#1 \mapsto #2}
\newcommand{\Gens}{\mathcal{G}_n}
\newcommand{\cons}[2]{#1(#2)}
\newcommand{\dom}{\operatorname{dom}}
\newcommand{\sat}[2]{#1 \models #2}
\newcommand{\WP}{\textnormal{\textsc{pre}}}
\newcommand{\wpre}[1]{\WP_{#1}}
\newcommand{\gam}{\gamma}
\newcommand{\absf}{\alpha}
\newcommand{\abst}[1]{\absf(#1)}
\newcommand{\rcomp}{\mathbin{\fatsemi}}
\newcommand{\consof}[1]{\Cons_{#1}}
\newcommand{\comm}[2]{[#1, #2]}

\newcommand{\projq}[2]{\Pi^{#1}_{#2}}
\newcommand{\gMeas}[1]{\gname{measure}_{#1}}
\newcommand{\gReset}[1]{\gname{reset}_{#1}}
\newcommand{\TopRel}{\top}
\newcommand{\join}{\sqcup}
\newcommand{\choice}[2]{\kw{if}\ (\ast)\ \{#1\}\ \kw{else}\ \{#2\}}
\newcommand{\kw}[1]{\mathbf{#1}}
\newcommand{\LoopC}[1]{\kw{while}\ (\ast)\ \{#1\}}
\newcommand{\psem}[1]{\mathcal{O}\llbracket #1 \rrbracket}

\newcommand{\lst}{\rho}
\newcommand{\Parities}{\mathcal{L}}
\newcommand{\supp}{\operatorname{supp}}
\newcommand{\gamL}{\gamma_{\mathrm{L}}}
\newcommand{\inv}[1]{v_{#1}}
\newcommand{\outv}[1]{y_{#1}}

%% file: intro.tex
Since the early 1980s, scientists have been studying \emph{quantum computing}, a model of
computation that builds upon the peculiarities of quantum
mechanics~\cite{feynman1982simulating,deutsch1985quantum}. Quantum computing can provide
exponential speedups on problems that are considered challenging for classical computers: for
instance, integer factorization~\cite{shor1994algorithms} and simulating
Hamiltonians~\cite{lloyd1996universal}, which is important for quantum chemistry, materials design,
and drug design~\cite{babbush2026grand}.
Because of these profound implications, a lot of interest has gone into building quantum computers
and understanding the limits of their computation. Today, we are on the cusp of a revolution:
academia and industry have built quantum processors that outperform classical computers on
specific tasks~\cite{arute2019quantum} and demonstrated prototypes of fault-tolerant quantum
computing on a variety of underlying hardware
technologies~\cite{bluvstein2024logical,google2025below}.

One of the most important problems in quantum computing is optimizing a computation so that it
fits the constraints of a device, such as its number of qubits and the cost of its
gates~\cite{fowler2012surface,litinski2019game}. As with
traditional compilers, the most powerful optimizations rely on a careful abstraction, or analysis,
of the program~\cite{cousot1977abstract}. An abstraction throws away information about a
computation, typically a circuit or a family of circuits, and in exchange makes questions about
the computation tractable: for instance, can these two gates be combined into one?

Researchers in programming languages, compilers, and the broader quantum computing
community have developed a series of abstractions of quantum
circuits~\cite{amy2014polynomial,amy2018verification,yu2021quantum,bichsel2023abstraqt,amy2025linear}.
Typically, these abstractions over-approximate the \emph{transition relation} of a quantum circuit.
One way to view the semantics of a quantum circuit is as a weighted transition relation: it tells us that the
system can go from $a$ to $b$ with some weight, or amplitude. Abstractions throw away some of this
information. For instance, some throw away the amplitudes and leave us with parity constraints~\cite{amy2014polynomial}; others first use the amplitudes to simplify the circuit's
path sum, a symbolic sum over the computational paths of the circuit, and then abstract it by polynomial relations between input and output
bits~\cite{amy2025linear}.

\paragraph{Pauli abstractions}
In this paper, we investigate another kind of abstraction, which we call the \emph{Pauli
abstraction}. The Pauli abstraction is inspired by the Clifford tableau, which is used for
simulating Clifford circuits. 
Clifford circuits are a restricted class of quantum circuits that, strikingly, can be simulated
efficiently on a classical computer. The traditional technique for doing
so~\cite{gottesman1998heisenberg,aaronson2004improved} tracks how the circuit maps
Pauli strings to Pauli strings, recording this in a \emph{tableau}; a Pauli string is a tensor
product of the Pauli matrices $\PX$, $\PY$, $\PZ$, and the identity. In the terms of physics, this
technique works in the \emph{Heisenberg picture}: it follows how the circuit transforms
observables, here Pauli strings.
A tableau can be thought of as a transition relation that tracks only Pauli strings, as opposed to
general quantum states. 

Inspired by these approaches, we present an abstraction of the semantics of quantum circuits.
Our abstraction represents a circuit by what we call an \emph{abstract relation}, which soundly
approximates the semantics of the circuit using two sets of constraints over Pauli strings. \emph{Transition constraints} specify
a partial transition relation over Pauli strings: each says that the circuit maps one Pauli string
to another. \emph{Commutation constraints} restrict the transition constraints to the Pauli strings
that, seen from the input of the circuit, commute with given Pauli strings. Intuitively, the transition constraints capture the
Clifford part of the circuit, and the commutation constraints capture its non-Clifford part. For a
Clifford circuit, the transition constraints precisely capture the semantics of the circuit up to
a global phase, and there are no commutation constraints. Our abstraction thus works in the Heisenberg picture,
whereas the linear and polynomial abstractions describe which basis states the circuit maps to
which, as in the Schr\"odinger picture. The abstraction is
polynomial in the size of the circuit in the worst case, and empirically efficient, as we
demonstrate in \cref{sec:evaluation}.

\paragraph{Contributions}
This paper makes conceptual, algorithmic, theoretical, and empirical contributions,
which we outline below.

At the conceptual level, we build upon the Clifford tableau idea and think of it as an over-approximation of
the transition relation of a circuit; we therefore cast it as an abstraction. This gives us a
technique for translating any quantum circuit into a polynomial-size abstraction, the Pauli
abstraction, which throws away information and helps us answer questions about the circuit.
Our abstraction also draws on \emph{Pauli-based computation} (PBC)~\cite{bravyi2016trading,litinski2019game}, a model of quantum computation in which every operation is a rotation about, or a measurement of, a multi-qubit Pauli string.
Our approach can be seen as treating the process of translating a circuit into PBC as a process of abstraction.

At the algorithmic level, we show how this abstraction can help us optimize circuits efficiently
and powerfully. Specifically, we demonstrate how it can help us eliminate $\gT$ gates, the non-Clifford gates that are the most expensive in
fault-tolerant quantum computing~\cite{bravyi2005universal,litinski2019game}, resulting in a
state-of-the-art technique for doing so that is much faster than the most precise existing one.
We also show how the analysis extends to dynamic circuits, that is, circuits with control
flow~\cite{cross2022openqasm3,amy2025linear}: measurements, conditionals, and loops.

At the theoretical level, we prove that our abstraction is strictly more precise than the
so-called linear abstractions that have been proposed earlier---the ones used for \emph{phase
folding}, an optimization that merges rotation gates~\cite{amy2014polynomial,nam2018automated}---and incomparable to the nonlinear, polynomial abstractions
introduced recently by \citet{amy2025linear}. Namely, we demonstrate that there are circuits for
which the polynomial abstractions, at every degree, are less precise than ours, and vice versa.

At the empirical level, we demonstrate that our abstraction is faster than the most precise
nonlinear techniques by a median of 37--52$\times$, and by more than four orders of magnitude on many circuits. Our analysis also demonstrates that
the two abstraction techniques, the Pauli abstraction and the polynomial abstraction~\cite{amy2025linear}, are indeed
incomparable in practice, though they agree on most circuits in a range of
benchmark suites that we have collected from the
literature~\cite{amy2014polynomial,yuan2026cobble,harkness2026ftcircuitbench,amy2025linear}.

Finally, in \cref{sec:verification}, we show that the same abstraction can verify properties of
circuits, for example that an ancilla returns to $\ket{0}$. We believe that, in addition to
optimization, it can form the basis of fast circuit verification techniques.

\paragraph{Implementation}
We implemented the Pauli abstraction and its phase-folding pass, PauliAbs, in tzap, an
open-source quantum circuit optimizer written in Rust, where the pass is called
\texttt{PhaseFoldPauli}. All definitions, lemmas, and theorems in this paper are formalized and
proven in Lean~4~\cite{moura2021lean4}. Everything is on the \texttt{pauli-eval} branch of tzap,
\url{https://github.com/qqq-wisc/tzap/tree/pauli-eval}: the version of the pass we evaluate, our
Rust port of state folding (the phase-folding pass of \citet{amy2025linear}), the analysis of programs with control flow, and the Lean development.

%% file: overview.tex
\newcommand{\cut}[1]{\slice[style={gray!70, dashed}]{\footnotesize #1}}

In this section, we present an overview of the Pauli abstraction and how it can be used for circuit optimization.
We assume that the reader is familiar with the basics of quantum computing---quantum states, circuits, and unitary matrices~\cite{nielsen2010quantum}.

\subsection{Pauli Strings and Clifford Tableaux}
\label{sec:overview-tableaux}

\paragraph{Gates as Pauli transformers}
Consider the circuit with a single Hadamard gate:
\begin{center}
\begin{quantikz}[column sep=0.25cm]
  \lstick{$q_1$} & \gate{\gH} &
\end{quantikz}
\end{center}
Its semantics is the unitary $\gH = \frac{1}{\sqrt 2}\bigl(\begin{smallmatrix} 1 & 1 \\ 1 & -1
\end{smallmatrix}\bigr)$. But we can also view it as a transformer of \emph{Pauli matrices}: the
bit flip $\PX$, which swaps $\ket{0}$ and $\ket{1}$; the phase flip $\PZ$, which sends $\ket{1}$ to
$-\ket{1}$; and their product $\PY = i\,\PX\PZ$. A gate $U$ \emph{maps} a Pauli matrix $P$ to $Q$ when
\[
  UP = QU,
\]
that is, when applying $P$ and then $U$ has the same effect as applying $U$ and then $Q$. A Hadamard
gate maps $\PZ$ to $\PX$ and $\PX$ to $\PZ$, since $\gH\PZ = \PX\gH$ and $\gH\PX = \PZ\gH$. We write
these two facts as constraints:
\[
  \pmap{\PZ}{\PX}, \qquad \pmap{\PX}{\PZ}.
\]
These two constraints capture $\gH$ precisely: up to a global phase, $\gH$ is the only unitary that
maps $\PZ$ to $\PX$ and $\PX$ to $\PZ$. They also determine what $\gH$ does to $\PY$, since a gate
that maps $P$ to $Q$ and $P'$ to $Q'$ also maps the product $PP'$ to $QQ'$.

\paragraph{Pauli strings}
On more qubits, the analogue of a Pauli matrix is a \emph{Pauli string}: a tensor product of one
Pauli matrix or identity $\PI$ per qubit, possibly with a phase $\pm 1$ or $\pm i$. We write
$\Xq{q}$, $\Yq{q}$, and $\Zq{q}$ for the string with $\PX$, $\PY$, or $\PZ$ on qubit $q$ and $\PI$
elsewhere, and place strings side by side to multiply them; on different qubits, this simply
combines them. For example, on two qubits, $\Xq{1} = \PX \tensor \PI$ and
$\Xq{1}\Xq{2} = \PX \tensor \PX$. We write $\gH_q$ for a Hadamard gate on qubit $q$, $\gCX_{c,t}$
for a $\gCX$ with control $c$ and target $t$, and $C_1 \seq C_2$ for the circuit that runs $C_1$
and then $C_2$. A $\gCX_{1,2}$ is captured by four constraints:
\[
  \pmap{\Xq{1}\Xq{2}}{\Xq{1}}, \qquad \pmap{\Zq{1}}{\Zq{1}}, \qquad
  \pmap{\Xq{2}}{\Xq{2}}, \qquad \pmap{\Zq{1}\Zq{2}}{\Zq{2}}.
\]
For instance, the first says that the $\gCX$ maps $\Xq{1}\Xq{2}$ to $\Xq{1}$, and the last that
it maps $\Zq{1}\Zq{2}$ to $\Zq{2}$.

\paragraph{Clifford tableau}
The \emph{Clifford} gates, such as $\gH$, $\gS$, and $\gCX$, are those that map Pauli strings to
Pauli strings. In general, a Clifford circuit on $n$ qubits is captured by $2n$ constraints
$\pmap{P}{W}$, one for each $W \in \{\Xq{1}, \Zq{1}, \dots, \Xq{n}, \Zq{n}\}$, which
say that the circuit maps $P$ to $W$. Since every Pauli string is, up to a phase, a product of the
strings $\Xq{q}$ and $\Zq{q}$, these constraints determine what the circuit does to every Pauli
string. They form the circuit's \emph{Clifford
tableau}~\cite{aaronson2004improved,gidney2021stim,paykin2026projective}: a compact description of
the circuit, using $2n$ Pauli strings instead of a $2^n \times 2^n$ matrix. Notice that this is a
somewhat unusual representation: the standard tableau lists what the circuit maps $\Xq{q}$ and
$\Zq{q}$ to, whereas ours lists what the circuit maps \emph{to} $\Xq{q}$ and $\Zq{q}$. It is thus
an \emph{inverse tableau}, but we simply call it a tableau.

Now take a Hadamard gate followed by a $\gCX$:
\begin{center}
\begin{quantikz}[column sep=0.25cm, row sep={0.75cm,between origins}]
  \lstick{$q_1$} & \gate{\gH} & \ctrl{1} & \\
  \lstick{$q_2$} & & \targ{} &
\end{quantikz}
\end{center}
We obtain its tableau by \emph{composing} the tableaux of its two gates, as we would compose two
transition relations. For example, the Hadamard gate maps $\Zq{1}\Xq{2}$ to $\Xq{1}\Xq{2}$, as its
constraint $\pmap{\Zq{1}}{\Xq{1}}$ says, and the $\gCX$ maps $\Xq{1}\Xq{2}$ to $\Xq{1}$. Chaining
the two,
\[
  \Zq{1}\Xq{2} \;\xrightarrow{\;\gH_1\;}\; \Xq{1}\Xq{2} \;\xrightarrow{\;\gCX_{1,2}\;}\; \Xq{1},
\]
so the whole circuit maps $\Zq{1}\Xq{2}$ to $\Xq{1}$. In general, the composition turns each
constraint $\pmap{P}{W}$ of the $\gCX$ into $\pmap{P'}{W}$, where $P'$ is the string that the
Hadamard gate maps to $P$, which we read off its constraints. Applied gate by gate, from left to
right, composition computes the tableau of any Clifford circuit. In full,
\[
  \pmap{\Zq{1}\Xq{2}}{\Xq{1}}, \qquad \pmap{\Xq{1}}{\Zq{1}}, \qquad
  \pmap{\Xq{2}}{\Xq{2}}, \qquad \pmap{\Xq{1}\Zq{2}}{\Zq{2}}.
\]

\paragraph{Transition constraints}
So far, we have read a tableau as a description of one particular circuit. But the tableau is
the starting point of our abstraction, so we now read it differently: as a set of \emph{transition
constraints} on an unknown operator $K$. An operator $K$ \emph{satisfies} a constraint
$\pmap{P}{Q}$ when $K$ maps $P$ to $Q$, that is, $KP = QK$, and it satisfies a set of constraints
when it satisfies each one. The abstraction stands for every operator that satisfies its
constraints, any of which might be the circuit we are analyzing. For a Clifford circuit, the
tableau is precise: up to a scalar, the only operator that satisfies it is the circuit itself.
Since the abstraction is a set of constraints, we can also drop some of them. The fewer
constraints, the more operators satisfy them, and the less the abstraction knows about the
circuit; dropping all of them leaves every operator. Dropping constraints is always sound, a fact
we will return to shortly.

\subsection{Abstracting Rotations with Axes}
\label{sec:overview-axes}

The Clifford tableau is a precise abstraction when we only have Clifford gates. But suppose we
add a $\gT$ gate, $\gT = \bigl(\begin{smallmatrix} 1 & 0 \\ 0 & e^{i\pi/4}
\end{smallmatrix}\bigr)$, which is not Clifford. It maps $\PZ$ to $\PZ$, but it maps $\PX$ to a
matrix that is not a Pauli matrix:
\[
  \gT\PZ = \PZ\gT, \qquad \gT\PX = \tfrac{1}{\sqrt{2}}(\PX + \PY)\,\gT.
\]
Our constraints relate Pauli strings, so they cannot capture this weighted sum. We could extend
them to weighted sums of Pauli strings, but these blow up: each $\gT$ gate can double the number of
terms, up to $4^n$ on $n$ qubits.

Let us add a $\gT_2$ after the $\gH$ and the $\gCX$:
\begin{center}
\begin{quantikz}[column sep=0.25cm, row sep={0.75cm,between origins}]
  \lstick{$q_1$} & \gate{\gH} & \ctrl{1} \cut{1} & & & \\
  \lstick{$q_2$} & & \targ{} & \gate{\gT} \cut{2} & &
\end{quantikz}
\end{center}
At cut~1, the abstraction is the tableau of $\gH_1 \seq \gCX_{1,2}$ above. The $\gT_2$ gate
breaks the constraint on $\Xq{2}$, but not the one on $\Zq{2}$. The obvious fix is to drop the
broken constraint. This is sound but imprecise: dropping one constraint forces later Clifford gates to
drop others, and the tableau soon empties, leaving an abstraction that stands for every
operator.

\paragraph{Axes}
We need a finer-grained way to relax the constraints than dropping them. So we keep every
constraint, examine the axis of each rotation, and maintain these axes alongside the tableau.
We will treat these axes as relaxations of the transition constraints.
Up to a global phase, a $\gT$ gate is the rotation $\rot{\PZ}{\pi/4}$ about $\PZ$, where
$\rot{\PZ}{\theta} = \cos\tfrac{\theta}{2}\, \PI - i \sin\tfrac{\theta}{2}\, \PZ$; replacing $\PZ$
with any Pauli string $A$ gives the rotation $\rot{A}{\theta}$ about the \emph{axis} $A$.

A Clifford circuit commutes past a rotation, changing only its axis: if $C$ maps $A'$ to $A$, then
\[
  C \seq \rot{A}{\theta} \;=\; \rot{A'}{\theta} \seq C.
\]
Here, the constraint $\pmap{\Xq{1}\Zq{2}}{\Zq{2}}$ gives
\[
  \gH_1 \seq \gCX_{1,2} \seq \gT_2 \;\equivp\; \rot{\Xq{1}\Zq{2}}{\pi/4} \seq \gH_1 \seq \gCX_{1,2}.
\]
We use this equation only to find the axis of the $\gT_2$ gate \emph{as seen from the input}; the
circuit itself stays as it is. In general, seen from the input, a rotation on qubit $q$ has as its
axis the left-hand side of the constraint on $\Zq{q}$. At cut~2, the abstraction is the tableau of
$\gH_1 \seq \gCX_{1,2}$, unchanged, together with the set of axes $\Axes = \{\Xq{1}\Zq{2}\}$.

\paragraph{Commutation constraints}
Two Pauli strings $P$ and $Q$ either commute ($PQ = QP$) or anticommute ($PQ = -QP$). A rotation about $A$
leaves alone every Pauli string that commutes with $A$ and scrambles every one that anticommutes
with it, as $\gT$ does to $\PX$. So a transition constraint still holds when its left-hand side
commutes with every axis, and each axis acts as a \emph{commutation constraint} that restricts the
transition constraints. Here, only the left-hand side $\Xq{2}$ of $\pmap{\Xq{2}}{\Xq{2}}$
anticommutes with the axis $\Xq{1}\Zq{2}$: this is the one constraint that $\gT_2$ breaks.
Commutation constraints relax the abstraction far more precisely than dropping: they leave the
tableau intact, so later gates cannot spread their effect, and they keep a product of broken
constraints whenever its left-hand side commutes with every axis. The operators that keep
these promises form the \emph{concretization} of the abstraction (\cref{sec:concretization}).

A bigger circuit with more rotations simply accumulates their axes. Adding a $\gT_1$ after
cut~2 adds the axis $\Xq{1}$, the left-hand side of the constraint on $\Zq{1}$, giving
\[
  \Axes = \{\Xq{1}\Zq{2},\ \Xq{1}\}.
\]
The abstraction records only the axes, as a set, so it forgets the order and angles of the rotations
(\cref{sec:compare-polynomial}). In exchange, the abstraction stays small: two constraints per
qubit and at most one axis per rotation.

\subsection{Phase Folding}
\label{sec:overview-folding}

The abstraction lets us merge two rotations into one when, seen from the input, they rotate about
the same axis, and no rotation in between disturbs that axis. Consider the circuit of
\cref{fig:overview-fold-before}, which has a $\gT$ gate on $q_2$ at each end and a series of
Clifford gates in between; \cref{fig:overview-fold} lists its abstraction at every cut. At cut~0,
the input, the abstraction is the tableau of the identity, with no axes. The first $\gT$ gate
rotates about $\Zq{2}$, so at cut~1, $\Axes = \{\Zq{2}\}$. Through cuts~2--4, the Clifford gates
rewrite the tableau, but at cut~5, just before the second $\gT$ gate, the tableau again has the
constraint $\pmap{\Zq{2}}{\Zq{2}}$; in fact, the Clifford gates amount to a single Hadamard gate
on $q_1$.

So the second $\gT$ gate also rotates
about $\Zq{2}$: the two $\gT$ gates do the same thing to the same axis, and no axis in between
anticommutes with it. They therefore merge into a single rotation by $\pi/2$, an $\gS$ gate
(\cref{fig:overview-fold-after}), and the circuit goes from two $\gT$ gates to none.
\Cref{sec:phase-folding} formalizes this merge.\footnote{This is akin to the way Pauli-based
computation merges rotations once the Clifford gates have been commuted past
them~\cite{litinski2019game,zhang2019optimizing}, except that we never rewrite the circuit into
that form: the abstraction finds the merge, and we apply it to the original circuit.}

This merge is out of reach for linear abstractions~\cite{amy2014polynomial} and for the
polynomial abstractions of \citet{amy2025linear} at any degree (\cref{sec:comparison}). Both lose
precision at Hadamard gates, and here the polynomial abstraction cannot recover it by rewriting.
Our abstraction treats Hadamard gates precisely, and can therefore
perform this merge.

\begin{figure}[t]
\centering
\begin{subfigure}[b]{0.55\textwidth}\centering
\begin{quantikz}[column sep=0.3cm, row sep={0.75cm,between origins}]
  \lstick{$q_1$} & \cut{0} & & \ctrl{1} \cut{2} & \gate{\gH} \cut{3} & \targ{} \cut{4} & \cut{5} & & \\
  \lstick{$q_2$} & & \gate{\gT} \cut{1} & \targ{} & \gate{\gH} & \ctrl{-1} & \gate{\gH} & \gate{\gT} &
\end{quantikz}
\caption{Before}
\label{fig:overview-fold-before}
\end{subfigure}%
\begin{subfigure}[b]{0.43\textwidth}\centering
\begin{quantikz}[column sep=0.2cm, row sep={0.75cm,between origins}]
  \lstick{$q_1$} & & \ctrl{1} & \gate{\gH} & \targ{} & & \\
  \lstick{$q_2$} & \gate{\gS} & \targ{} & \gate{\gH} & \ctrl{-1} & \gate{\gH} &
\end{quantikz}
\caption{After}
\label{fig:overview-fold-after}
\end{subfigure}

\vspace{2ex}
{\small
\renewcommand{\arraystretch}{1.2}
\begin{tabular}{@{}c@{\qquad}cccc@{\qquad}c@{}}
\toprule
cut & \multicolumn{4}{c}{transition constraints} & commutation constraints \\
\midrule
0 & $\pmap{\Xq{1}}{\Xq{1}}$ & $\pmap{\Zq{1}}{\Zq{1}}$ & $\pmap{\Xq{2}}{\Xq{2}}$
  & $\pmap{\Zq{2}}{\Zq{2}}$ & $\emptyset$ \\
1 & $\pmap{\Xq{1}}{\Xq{1}}$ & $\pmap{\Zq{1}}{\Zq{1}}$ & $\pmap{\Xq{2}}{\Xq{2}}$
  & $\pmap{\Zq{2}}{\Zq{2}}$ & $\{\Zq{2}\}$ \\
2 & $\pmap{\Xq{1}\Xq{2}}{\Xq{1}}$ & $\pmap{\Zq{1}}{\Zq{1}}$ & $\pmap{\Xq{2}}{\Xq{2}}$
  & $\pmap{\Zq{1}\Zq{2}}{\Zq{2}}$ & $\{\Zq{2}\}$ \\
3 & $\pmap{\Zq{1}}{\Xq{1}}$ & $\pmap{\Xq{1}\Xq{2}}{\Zq{1}}$ & $\pmap{\Zq{1}\Zq{2}}{\Xq{2}}$
  & $\pmap{\Xq{2}}{\Zq{2}}$ & $\{\Zq{2}\}$ \\
4 & $\pmap{\Zq{1}}{\Xq{1}}$ & $\pmap{\Xq{1}}{\Zq{1}}$ & $\pmap{\Zq{2}}{\Xq{2}}$
  & $\pmap{\Xq{2}}{\Zq{2}}$ & $\{\Zq{2}\}$ \\
5 & $\pmap{\Zq{1}}{\Xq{1}}$ & $\pmap{\Xq{1}}{\Zq{1}}$ & $\pmap{\Xq{2}}{\Xq{2}}$
  & $\pmap{\Zq{2}}{\Zq{2}}$ & $\{\Zq{2}\}$ \\
\bottomrule
\end{tabular}}
\caption{Phase folding. The table gives the abstraction of the circuit in (a) at each cut. At cut~5,
the constraint $\pmap{\Zq{2}}{\Zq{2}}$ says that, seen from the input, the second $\gT$ gate
rotates about $\Zq{2}$, as the first one does; and no axis anticommutes with $\Zq{2}$. So the two
$\gT$ gates merge into an $\gS$ gate.}
\label{fig:overview-fold}
\end{figure}

\subsection{Measurement and Control Flow}
\label{sec:overview-control}

Some quantum programs also measure qubits and branch on the outcomes, as in the program
\[
  \gH_1 \seq\ b \gets \gMeas{1} \seq\ \kw{if}\ (b)\ \{\, \gX_2 \,\},
\]
which measures $q_1$ and corrects $q_2$ depending on the outcome. The Pauli abstraction handles
these, too (\cref{sec:control-flow}). Measuring $q_1$ leaves alone the Pauli strings that commute
with $\Zq{1}$, just like a rotation about $\Zq{1}$, so a measurement adds an axis. The abstraction
does not track outcomes, so it analyzes both branches of a conditional and then \emph{joins}
their abstractions: the join keeps the transition constraints on which the branches agree, drops
the others, and takes the union of the axes. Here, the $\gX_2$ in the $\kw{if}$ branch flips the
sign of the constraint on $\Zq{2}$, so the join drops it. 
Loops are handled similarly, by joining the abstractions of more and more
iterations until we arrive at a fixpoint.

\paragraph{Relation to other abstractions}
Viewing every rotation from the input of the circuit, as a rotation about a Pauli string, is not
new. Pauli-based computation~\cite{bravyi2016trading,litinski2019game} turns a circuit into
one in which every operation is a rotation about a Pauli string. The axes of our abstraction are those Pauli strings; we keep them as a set
and forget their order and angles. In \cref{sec:comparison}, we show that the Pauli abstraction
is more precise than linear abstractions~\cite{amy2014polynomial}, which forget everything about
a qubit at a Hadamard gate. We also show, interestingly, that it is incomparable to the recent polynomial abstractions
of \citet{amy2025linear}, which work over path sums~\cite{amy2018verification}: on some circuits,
each finds facts that the other misses.

%% file: abstractions.tex
In this section, we define the Pauli abstraction, which over-approximates the transition relation
of a circuit by a set of transition constraints together with a set of commutation constraints,
or axes. We then prove it sound and bound its size.

\subsection{Pauli Strings and Circuits}
\label{sec:circuits}

\input{background}

\subsection{Abstract Relations}
\label{sec:domain}

We now formalize the two kinds of constraints of \cref{sec:overview}: transition constraints,
which describe the Clifford part of a circuit, and commutation constraints, which record the axes
of its rotations. Together, they form an abstract relation.

\begin{definition}[Transition constraints and models]
\label[definition]{def:models}
Let $\Gens = \{\Xq{1}, \Zq{1}, \dots, \Xq{n}, \Zq{n}\}$ be the \emph{generators}. A set of
\emph{transition constraints} $\Cons$, or \emph{tableau}, has at most one constraint
$\pmap{\cons{\Cons}{W}}{W}$ for each generator $W \in \Gens$, where $\cons{\Cons}{W} \in \Paulis$.
We write $\dom(\Cons) \subseteq \Gens$ for the generators on which $\Cons$ has a constraint, and
call $\Cons$ \emph{full} if $\dom(\Cons) = \Gens$ and \emph{partial} otherwise.
A unitary $V \in \Unitaries$ is a \emph{model} of $\Cons$, written $\sat{V}{\Cons}$, when
\[
  \cons{\Cons}{W} = V\adj W V
  \qquad\text{for every generator } W \in \dom(\Cons),
\]
that is, when $V$ maps $\cons{\Cons}{W}$ to $W$.
\end{definition}

The fewer constraints a tableau has, the more models it has. A full tableau determines its models
up to a global phase.

\begin{definition}[Abstract relations]
\label[definition]{def:abstract-relations}
An \emph{abstract relation} $\sigma = (\Cons, \Axes)$ consists of transition constraints $\Cons$
that have a model, together with a finite set $\Axes \subseteq \Paulis$ of \emph{commutation constraints},
or \emph{axes}. We also designate a special abstract relation $\TopRel$, which denotes the empty
set of constraints. We write $\Dom$ for the set of abstract relations, including $\TopRel$.
\end{definition}

Consider the following example from \cref{sec:overview}:

\begin{example}
\label[example]{ex:abstract-relation}
The circuit $\gH_1 \seq \gCX_{1,2} \seq \gT_2$ of \cref{sec:overview-axes} is abstracted by the
abstract relation $\sigma = (\Cons, \Axes)$ (computed in \cref{ex:rel-seq}) with
\[
  \pmap{\Zq{1}\Xq{2}}{\Xq{1}}, \qquad \pmap{\Xq{1}}{\Zq{1}}, \qquad
  \pmap{\Xq{2}}{\Xq{2}}, \qquad \pmap{\Xq{1}\Zq{2}}{\Zq{2}}, \qquad
  \Axes = \{\Xq{1}\Zq{2}\}.
\]
\end{example}

\subsection{The Concretization of an Abstract Relation}
\label{sec:concretization}

To define the concretization of an abstract relation, we first need, for each Pauli string $P$,
the Pauli string that the transition constraints map to $P$. As in \cref{sec:overview-tableaux},
we compute it by replacing each $\PX$ and $\PZ$ in $P$ with the left-hand side of its constraint.
We call it the \emph{preimage} of $P$. If the tableau is partial, it may lack a constraint that
this replacement needs, and then $P$ has no preimage.

\begin{definition}[Preimage]
\label[definition]{def:wp}
For transition constraints $\Cons$, the preimage of a Pauli string
$P = i^k\, P_1 \tensor \cdots \tensor P_n$ is
\[
  \wpre{\Cons}(P) = i^k\, w_1(P_1) \cdots w_n(P_n),
  \qquad\text{where}\quad
  w_q(P_q) =
  \begin{cases}
    \Id & \text{if } P_q = \PI, \\
    \cons{\Cons}{\Xq{q}} & \text{if } P_q = \PX, \\
    \cons{\Cons}{\Zq{q}} & \text{if } P_q = \PZ, \\
    i\, \cons{\Cons}{\Xq{q}}\, \cons{\Cons}{\Zq{q}} & \text{if } P_q = \PY.
  \end{cases}
\]
The last case follows from $\PY = i\,\PX\PZ$. So $\wpre{\Cons}(P)$ is defined when
$\Xq{q} \in \dom(\Cons)$ for every $q$ with $P_q \in \{\PX, \PY\}$ and $\Zq{q} \in \dom(\Cons)$
for every $q$ with $P_q \in \{\PZ, \PY\}$, and undefined otherwise. For a set $\Axes$ of Pauli
strings, $\wpre{\Cons}(\Axes) = \{\, \wpre{\Cons}(A) \mid A \in \Axes \,\}$, which is defined
when $\wpre{\Cons}(A)$ is defined for every $A \in \Axes$.
\end{definition}

\begin{lemma}[Preimages are conjugations]
\label[lemma]{lem:wp-compute}
If $\sat{V}{\Cons}$ and $\wpre{\Cons}(P)$ is defined, then $\wpre{\Cons}(P) = V\adj P V$. In
particular, $\wpre{\Cons}(W) = \cons{\Cons}{W}$ for every generator $W \in \dom(\Cons)$, and if
$\wpre{\Cons}(P)$ and $\wpre{\Cons}(Q)$ are defined, then so is
$\wpre{\Cons}(PQ) = \wpre{\Cons}(P)\, \wpre{\Cons}(Q)$.
\end{lemma}

So the preimage of $P$, when defined, is the Pauli string that every model of $\Cons$ maps to
$P$. We can now say which operators an abstract relation stands for.

\paragraph{Without axes}
Let us start with no axes. Then the abstract relation is just a set of transition constraints, and
as in \cref{sec:overview-tableaux}, it stands for every operator that satisfies them:
\[
  \gam(\Cons, \emptyset) = \{\, K \in \Ops \mid
    K\, \cons{\Cons}{W} = W K \text{ for every generator } W \in \dom(\Cons) \,\}.
\]
Checking the generators is enough. If $K$ maps $P'$ to $P$ and $Q'$ to $Q$, it also maps $P'Q'$
to $PQ$, so an operator in $\gam(\Cons, \emptyset)$ maps $\wpre{\Cons}(P)$ to $P$ for every Pauli
string $P$ that has a preimage. A full tableau pins the operator down: the operators that satisfy
the tableau $\consof{G}$ of a Clifford unitary $G$ are the multiples of $G$, since only scalars
commute with every Pauli string.

\paragraph{With axes}
Now let us add axes. Recall from \cref{sec:overview-axes} that a rotation about $A$ leaves alone
the Pauli strings that commute with $A$ and scrambles the ones that anticommute with it. So a
transition constraint should count only when its left-hand side commutes with every axis. The
obvious fix is to keep the definition above and check only those generators. But this loses too
much. Consider the one-qubit circuit
\[
  \gS_1\adj \seq \gH_1 \seq \gT_1 \seq \gH_1 \seq \gS_1,
\]
which rotates about $\Yq{1}$. Its Clifford gates cancel, so its abstraction is the tableau of the
identity with the axis $\Yq{1}$, and every preimage is the string itself. Both generators, $\Xq{1}$
and $\Zq{1}$, anticommute with $\Yq{1}$, so we would check nothing, and every operator, $\Zq{1}$
included, would be in the concretization. Yet the circuit does map $\Yq{1}$ to $\Yq{1}$, since a
rotation leaves its own axis alone, whereas $\Zq{1}$ maps $\Yq{1}$ to $-\Yq{1}$. The lost fact is the product of two
transition constraints: multiplying $\pmap{\Xq{1}}{\Xq{1}}$ and $\pmap{\Zq{1}}{\Zq{1}}$, with a
phase $i$ on both sides, gives
\[
  \pmap{i\,\Xq{1}\Zq{1}}{i\,\Xq{1}\Zq{1}}, \quad\text{that is,}\quad \pmap{\Yq{1}}{\Yq{1}}.
\]
Neither left-hand side $\Xq{1}$ nor $\Zq{1}$ commutes with the axis, but their product $\Yq{1}$
does.

So with axes, we can no longer check one generator at a time. Instead, we check every Pauli
string whose preimage commutes with every axis.

\begin{definition}[Concretization]
\label[definition]{def:concretization}
An abstract relation $\sigma = (\Cons, \Axes)$ \emph{tracks} a Pauli string $P$ when
$\wpre{\Cons}(P)$ is defined and commutes with every $A \in \Axes$. The concretization of $\sigma$
is
\[
  \gam(\sigma) = \{\, K \in \Ops \mid
    K\, \wpre{\Cons}(P) = P\, K \text{ for every } P \text{ tracked by } \sigma \,\},
\]
and $\gam(\TopRel) = \Ops$.
\end{definition}

With no axes, $\sigma$ tracks every Pauli string that has a preimage, and the definition agrees
with $\gam(\Cons, \emptyset)$ above. In our example, $\sigma$ tracks $\PI$ and $\Yq{1}$, up to a
phase, so $\gam(\sigma)$ is the set of operators that commute with $\Yq{1}$; it contains the
circuit, and not $\Zq{1}$.

This is why we call the axes commutation constraints: each axis restricts the transition
constraints to the Pauli strings whose preimage commutes with it. Adding an axis therefore never
adds a tracked string, so it can only enlarge $\gam(\sigma)$: it relaxes the abstraction. Dropping a
transition constraint does the same.

\begin{example}
\label[example]{ex:concretization}
On one qubit, let $\sigma = (\Cons, \{\Zq{1}\})$, where $\Cons$ is $\pmap{\Xq{1}}{\Xq{1}}$ and
$\pmap{\Zq{1}}{\Zq{1}}$; this is the abstraction of a $\gT$ gate (\cref{fig:alpha}). Here
$\wpre{\Cons}(P) = P$. Up to a phase, the tracked strings are $\PI$ and $\Zq{1}$, which commute
with the axis $\Zq{1}$, but not $\Xq{1}$ or $\Yq{1}$, which anticommute with it. So $\gam(\sigma)$
consists of the operators $K$ with $K\Zq{1} = \Zq{1}K$, the diagonal ones. They include $\gT$,
and also every other Z-rotation, since the abstraction forgets the angle.
\end{example}

\subsection{Abstracting Circuits}
\label{sec:abstraction}

We are now ready to define how to over-approximate the semantics of a circuit as an abstract
relation. \Cref{fig:alpha} defines the abstraction $\abst{C}$ of a circuit $C$ by structural
recursion: it abstracts the two kinds of primitive gates, Clifford gates and Z-rotations, directly,
and composes the abstract relations of circuits that run one after the other.

\begin{figure}[tb]
\centering
\begin{align*}
  \abst{G} &= (\consof{G}, \emptyset),
    & \consof{G} &= \{\, \pmap{G\adj W G}{W} \mid W \in \Gens \,\} \qquad (G \in \Cliffords) \\
  \abst{\gRz{q}{\theta}} &= (\consof{\Id}, \{\Zq{q}\}),
    & \consof{\Id} &= \{\, \pmap{W}{W} \mid W \in \Gens \,\} \\
  \abst{C_1 \seq C_2} &= \abst{C_1} \rcomp \abst{C_2}
\end{align*}
\begin{align*}
  (\Cons_1, \Axes_1) \rcomp (\Cons_2, \Axes_2)
    &= \begin{cases}
      \bigl(\Cons_1 \rcomp \Cons_2,\ \Axes_1 \cup \wpre{\Cons_1}(\Axes_2)\bigr)
        & \text{if } \wpre{\Cons_1}(\Axes_2) \text{ is defined,} \\
      \TopRel & \text{otherwise}
    \end{cases} \\
  \Cons_1 \rcomp \Cons_2
    &= \{\, \pmap{\wpre{\Cons_1}(\cons{\Cons_2}{W})}{W} \mid
      W \in \dom(\Cons_2),\ \wpre{\Cons_1}(\cons{\Cons_2}{W}) \text{ is defined} \,\}
\end{align*}
\caption{The abstraction $\abst{C}$ of a circuit $C$ (top) and the composition of abstract
relations (bottom). The tableau $\consof{G}$ of a Clifford gate $G$ has one constraint for each
generator $W$; $\consof{\Id}$ is the tableau of the identity. Composing $\TopRel$ with anything
gives $\TopRel$.}
\label{fig:alpha}
\end{figure}

\begin{definition}[Abstraction]
\label[definition]{def:abstraction}
The abstraction $\abst{C} \in \Dom$ of a circuit $C$ is defined in \cref{fig:alpha}.
\end{definition}

\paragraph{Clifford gates}
We abstract a Clifford gate $G$ by its tableau $\consof{G}$, as in \cref{sec:overview-tableaux}:
its constraints map the preimage $G\adj W G$ of each generator $W$ to $W$, and it has
no axes.

\paragraph{Z-rotations}
A Z-rotation of qubit $q$ has no Clifford part, so its constraints are those of the identity,
$\consof{\Id}$. We keep all of them, even $\pmap{\Xq{q}}{\Xq{q}}$, which the rotation breaks, and
record instead that the rotation is about $\Zq{q}$, as in \cref{sec:overview-axes}.

\paragraph{Sequential composition}
To abstract a circuit that runs $C_1$ and then $C_2$, we compose their abstract relations
$\sigma_1$ and $\sigma_2$. We write the composition $\sigma_1 \rcomp \sigma_2$ left to right, in the same order as the
circuit. As in
\cref{sec:overview-tableaux}, each left-hand side of $\Cons_2$ is a Pauli string between $C_1$
and $C_2$, and $\wpre{\Cons_1}$ translates it to the input of $C_1$. The axes of $\sigma_2$ are
also Pauli strings between the two circuits, so we translate them in the same way, as in
\cref{sec:overview-axes}, and add them to the axes of $\sigma_1$. If $\Cons_1$ is partial, some
preimages under $\Cons_1$ may be undefined. If $\wpre{\Cons_1}(\cons{\Cons_2}{W})$ is undefined
for a constraint $\pmap{\cons{\Cons_2}{W}}{W}$ of $\Cons_2$, the composition drops the constraint
on $W$. If $\wpre{\Cons_1}(A)$ is undefined for an axis $A$ of $\sigma_2$, the composition cannot
express that axis at the input of $C_1$, so it returns $\TopRel$. Neither happens for circuits as defined in \cref{def:circuits}: the abstractions of gates have
full tableaux, and composition keeps them full. Both happen once we add control flow, whose joins
produce partial tableaux (\cref{sec:join}). If $\sat{V_1}{\Cons_1}$ and
$\sat{V_2}{\Cons_2}$, then $\sat{V_2 V_1}{\Cons_1 \rcomp \Cons_2}$: the composition has a model,
so it is an abstract relation.

\begin{example}
\label[example]{ex:rel-seq}
$\abst{\gH_1}$ has the constraints $\pmap{\Zq{1}}{\Xq{1}}$ and $\pmap{\Xq{1}}{\Zq{1}}$, and
$\abst{\gCX_{1,2}}$ has the constraints $\pmap{\Xq{1}\Xq{2}}{\Xq{1}}$ and
$\pmap{\Zq{1}\Zq{2}}{\Zq{2}}$; in both, the other constraints are $\pmap{\Xq{q}}{\Xq{q}}$ and
$\pmap{\Zq{q}}{\Zq{q}}$, and neither has axes. In $\abst{\gH_1} \rcomp \abst{\gCX_{1,2}}$, the
constraint $\pmap{\Xq{1}\Xq{2}}{\Xq{1}}$ of the $\gCX$ becomes $\pmap{\Zq{1}\Xq{2}}{\Xq{1}}$, since
\[
  \wpre{\consof{\gH_1}}(\Xq{1}\Xq{2})
    = \wpre{\consof{\gH_1}}(\Xq{1})\, \wpre{\consof{\gH_1}}(\Xq{2})
    = \Zq{1}\Xq{2},
\]
and similarly we get $\pmap{\Xq{1}}{\Zq{1}}$, $\pmap{\Xq{2}}{\Xq{2}}$, and
$\pmap{\Xq{1}\Zq{2}}{\Zq{2}}$. This is the tableau of $\gH_1 \seq \gCX_{1,2}$ from
\cref{sec:overview-tableaux}; call it $\Cons$. Composing with $\abst{\gT_2}$ leaves $\Cons$
unchanged and adds the axis $\wpre{\Cons}(\Zq{2}) = \Xq{1}\Zq{2}$, giving the abstract relation
of \cref{ex:abstract-relation}.
\end{example}

\Cref{fig:abstractions} lists the abstractions of standard gates. Each Clifford gate changes at
most two constraints; a Z-rotation changes none and adds one axis.

\begin{figure}[t!]
\centering
\renewcommand{\arraystretch}{1.3}
\begin{tabular}{@{}lll@{}}
\toprule
gate & transition constraints & commutation constraints \\
\midrule
$\gH_q$ & $\pmap{\Zq{q}}{\Xq{q}}$, $\pmap{\Xq{q}}{\Zq{q}}$ & $\emptyset$ \\
$\gS_q$ & $\pmap{-\Yq{q}}{\Xq{q}}$ & $\emptyset$ \\
$\gX_q$ & $\pmap{-\Zq{q}}{\Zq{q}}$ & $\emptyset$ \\
$\gZ_q$ & $\pmap{-\Xq{q}}{\Xq{q}}$ & $\emptyset$ \\
$\gCX_{c,t}$ & $\pmap{\Xq{c} \Xq{t}}{\Xq{c}}$, $\pmap{\Zq{c} \Zq{t}}{\Zq{t}}$ & $\emptyset$ \\
\midrule
$\gRz{q}{\theta}$ & & $\{\Zq{q}\}$ \\
\bottomrule
\end{tabular}
\caption{Abstractions of standard gates, which agree with
\cref{fig:alpha}. Unlisted transition constraints are
$\pmap{\Xq{r}}{\Xq{r}}$ and $\pmap{\Zq{r}}{\Zq{r}}$.}
\label{fig:abstractions}
\end{figure}

\subsection{Soundness}
\label{sec:soundness}

Finally, we show that the abstraction is sound: the semantics of every circuit is in the
concretization of its abstraction. In other words, whenever the abstraction of a circuit tracks a
Pauli string $P$, the circuit maps $\wpre{\Cons}(P)$ to $P$. For instance, in
\cref{ex:abstract-relation}, $\wpre{\Cons}(\Xq{1}) = \Zq{1}\Xq{2}$ commutes with the axis
$\Xq{1}\Zq{2}$, so the circuit maps $\Zq{1}\Xq{2}$ to $\Xq{1}$.

\begin{theorem}[Soundness]
\label[theorem]{thm:soundness}
For every circuit $C$, $\sem{C} \in \gam(\abst{C})$.
\end{theorem}

The intuition is the one of \cref{sec:overview-axes}: the constraints are exact for the Clifford
gates, a rotation leaves alone the Pauli strings that commute with its axis, and sequential
composition preserves both facts.

\subsection{Size of the Abstraction}
\label{sec:size}

An abstract relation is small. A Pauli string on $n$ qubits takes $2n + 2$ bits: an $\PX$ bit
and a $\PZ$ bit for each qubit, and two bits for the phase $i^k$.

\paragraph{Transition constraints}
A full tableau has one left-hand side for each of the $2n$ generators, so it takes $4n^2 + 4n$
bits, whatever the circuit. A partial tableau, which arises in programs with control flow
(\cref{sec:control-flow}), needs one more bit for each generator, to mark whether it is in
$\dom(\Cons)$.

\paragraph{Commutation constraints}
Each rotation adds at most one axis, and $\Axes$ is a set, so two rotations about the same axis
share it. A circuit with $k$ rotations therefore has at most $k$ axes, which take at most
$k(2n + 2)$ bits. Unlike the tableau, the axes grow with the circuit, and they dominate once
$k > 2n$. In all, the abstraction of a circuit on $n$ qubits with $k$ rotations takes
$O(n^2 + kn)$ bits, independent of its number of Clifford gates.

%% file: background.tex
Throughout, we fix a number $n \geq 1$ of qubits, numbered $1, \dots, n$. We write $\Ops$ for
the set of $2^n \times 2^n$ complex matrices and $\Unitaries \subseteq \Ops$ for the unitary ones.

\paragraph{Pauli strings}
The Pauli matrices are
\[
  \PI = \begin{pmatrix} 1 & 0 \\ 0 & 1 \end{pmatrix}, \qquad
  \PX = \begin{pmatrix} 0 & 1 \\ 1 & 0 \end{pmatrix}, \qquad
  \PY = \begin{pmatrix} 0 & -i \\ i & 0 \end{pmatrix}, \qquad
  \PZ = \begin{pmatrix} 1 & 0 \\ 0 & -1 \end{pmatrix}.
\]
A \emph{Pauli string} is a matrix $i^k\, P_1 \tensor \cdots \tensor P_n$ with $k \in \Z_4$ and
$P_1, \dots, P_n \in \PauliLetters$. We write $\Paulis$ for the set of Pauli strings, and
$\Xq{q}$, $\Yq{q}$, and $\Zq{q}$ for the strings with $\PX$, $\PY$, or $\PZ$ on qubit $q$ and
$\PI$ elsewhere. The product of two Pauli strings is a Pauli string, and two Pauli strings either
commute or anticommute. We write $\comm{P}{Q} = PQ - QP$ for the commutator, and say that an
operator $K$ \emph{maps} a Pauli string $P$ to a Pauli string $Q$ when $KP = QK$.

\paragraph{Circuits}
The Clifford gates are those that map Pauli strings to Pauli
strings~\cite{gottesman1998heisenberg}, which is what makes them easy to track; non-Clifford
gates, such as $\gT$, do not.

\begin{definition}[Clifford unitaries]
\label[definition]{def:cliffords}
The \emph{Clifford unitaries} are the unitaries $G$ for which $G\adj \Xq{q} G$ and
$G\adj \Zq{q} G$ are Pauli strings:
\[
  \Cliffords = \{\, G \in \Unitaries \mid G\adj \Xq{q} G \in \Paulis \text{ and }
    G\adj \Zq{q} G \in \Paulis \text{ for every qubit } q \,\}.
\]
\end{definition}

Since every Pauli string is a product of strings $\Xq{q}$ and $\Zq{q}$ and a phase, $G\adj P G$
is then a Pauli string for every Pauli string $P$, and $G$ maps it to $P$. The
standard Clifford gates are
\[
  \gH = \frac{1}{\sqrt 2}\begin{pmatrix} 1 & 1 \\ 1 & -1 \end{pmatrix}, \qquad
  \gS = \begin{pmatrix} 1 & 0 \\ 0 & i \end{pmatrix}, \qquad
  \gCX = \begin{pmatrix}
    1 & 0 & 0 & 0 \\
    0 & 1 & 0 & 0 \\
    0 & 0 & 0 & 1 \\
    0 & 0 & 1 & 0
  \end{pmatrix}
\]
together with the Pauli gates $\gX$ and $\gZ$. We write $\gH_q$, $\gS_q$, $\gX_q$, and $\gZ_q$ for
a gate applied to qubit $q$ and the identity elsewhere, and $\gCX_{c,t}$ for a $\gCX$ with control
$c$ and target $t \neq c$.

The non-Clifford gates we consider are rotations of a single qubit about $\PZ$. Together
with the Clifford gates, they suffice to approximate any
unitary~\cite{nielsen2010quantum,ross2016optimal}.

\begin{definition}[Z-rotations]
\label[definition]{def:rotations}
For an angle $\theta \in \R$, the \emph{Z-rotation} by $\theta$ is
\[
  \rot{\PZ}{\theta} = e^{-i\theta \PZ/2} = \cos\tfrac{\theta}{2}\, \PI - i \sin\tfrac{\theta}{2}\, \PZ.
\]
We write $\gRz{q}{\theta}$ for $\rot{\PZ}{\theta}$ applied to qubit $q$ and the identity elsewhere.
\end{definition}

Up to a global phase, $\gT_q$ is $\gRz{q}{\pi/4}$, $\gT_q\adj$ is $\gRz{q}{-\pi/4}$, and $\gS_q$ is $\gRz{q}{\pi/2}$.
A \emph{Clifford+$\gT$} circuit is one whose only non-Clifford gates are $\gT$ and $\gT\adj$.
We define a circuit as either a Clifford gate $G$, a Z-rotation of some qubit $q$,
or the sequential composition of two circuits. Later, in \cref{sec:control-flow}, we extend
circuits to programs with measurement, reset, conditionals, and loops.

\begin{definition}[Circuits]
\label[definition]{def:circuits}
Circuits are generated by
\[
  C \;::=\; G \;\mid\; \gRz{q}{\theta} \;\mid\; C \seq C,
\]
where $G \in \Cliffords$, $q \in \{1, \dots, n\}$, and $\theta \in \R$.
\end{definition}

The semantics of a circuit is the unitary it implements. Since $C_1 \seq C_2$ runs $C_1$ first, its
unitary multiplies the two in the reverse order.

\begin{definition}[Semantics]
\label[definition]{def:semantics}
The semantics $\sem{C} \in \Unitaries$ of a circuit $C$ is
\begin{align*}
  \sem{G} &= G, \\
  \sem{\gRz{q}{\theta}} &= \gRz{q}{\theta}, \\
  \sem{C_1 \seq C_2} &= \sem{C_2}\,\sem{C_1}.
\end{align*}
\end{definition}

Two unitaries that differ only by a global phase are physically indistinguishable: no measurement
can tell them apart. We therefore compare circuits up to a global phase.

\begin{definition}[Equivalence]
\label[definition]{def:equivalence}
Two unitaries are \emph{equivalent}, $U \equivp U'$, when $U = e^{i\varphi}\, U'$ for some
$\varphi \in \R$. Two circuits are equivalent, $C_1 \equivp C_2$, when
$\sem{C_1} \equivp \sem{C_2}$.
\end{definition}

%% file: phase-folding.tex
In \cref{sec:overview-folding}, we merged two $\gT$ gates because, seen from the input, both
rotated about $\Zq{2}$. The following theorem says when such a merge is safe.

\begin{theorem}[Phase folding]
\label[theorem]{thm:phase-folding}
Let $\abst{C} = (\Cons, \Axes)$. If $\wpre{\Cons}(\Zq{q'}) = \pm\Zq{q}$ and $\Zq{q}$ commutes
with every commutation constraint $A \in \Axes$, then
\[
  \gRz{q}{\theta} \seq C \seq \gRz{q'}{\theta'}
  \;\equivp\;
  \gRz{q}{\theta \pm \theta'} \seq C,
\]
with the same sign.
\end{theorem}

In words: seen from the input of $C$, the second rotation is also about $\pm\Zq{q}$, and
no rotation in between disturbs $\Zq{q}$. So we can drop the second rotation and add its angle,
with that sign, to the first. Since $\equivp$ is preserved by sequential composition, the merge
applies anywhere inside a larger circuit.

\Cref{thm:phase-folding} tells us when two rotations can merge. \Cref{alg:phase-folding} turns
it into a single pass over the circuit: the algorithm walks the input
circuit $C$ from left to right, copying its gates into an output circuit $D$ and maintaining the
abstraction $(\Cons, \Axes) = \abst{D}$ as it goes, by composing with the abstraction of each gate it
appends (\cref{fig:alpha}). The tableau $\Cons$ describes the Clifford gates of $D$, and $\Axes$
holds the axes of its rotations, one per rotation. The algorithm keeps $\Axes$ as a list, in the
order of the rotations in $D$, because the fold test below depends on that order.

Clifford gates are simple: the algorithm copies each one into $D$ and composes its tableau into
$\Cons$; the axes do not change. Rotations are where the work happens. When the algorithm reaches a rotation
$\gRz{q}{\theta}$, it first asks what the rotation rotates about, seen from the input of $D$. The
tableau answers right away: the axis is $A = \wpre{\Cons}(\Zq{q})$, as in
\cref{sec:overview-axes}. The algorithm then looks back through $\Axes$ for the axis of an earlier
rotation that equals $A$ up to a sign $s = \pm 1$, and that no later rotation disturbs, that is,
that commutes with every axis after it in $\Axes$. If it finds one, the new rotation folds into
the earlier one: the algorithm adds $s\theta$ to the angle of the earlier rotation and drops the
new one, and the abstraction stays the same. Otherwise, it appends the new rotation to $D$, and
composing with its abstraction appends $A$ to $\Axes$.

Why is a fold safe? Seen from the input of $D$, the two rotations rotate about the same axis, and
every rotation between them commutes with it. This is the hypothesis of
\cref{thm:phase-folding}, applied to the part of $D$ after the earlier rotation and translated to
the input of $D$. The translation is harmless: a preimage is a conjugation
(\cref{lem:wp-compute}), so it preserves both equality and commutation.

\begin{algorithm}[t!]
\caption{Phase folding.}
\label{alg:phase-folding}
\begin{algorithmic}[1]
\Require a circuit $C$ of Clifford gates and Z-rotations
\Ensure a circuit $D \equivp C$
\State $D \gets$ the empty circuit; \ $(\Cons, \Axes) \gets (\consof{\Id}, \emptyset)$
  \Comment{the abstraction of $D$}
\For{each gate $g$ of $C$, from left to right}
  \If{$g$ is a Clifford gate}
    \State append $g$ to $D$; \ $(\Cons, \Axes) \gets (\Cons, \Axes) \rcomp \abst{g}$
      \Comment{$\Cons \gets \Cons \rcomp \consof{g}$}
  \Else \Comment{$g = \gRz{q}{\theta}$}
    \State $A \gets \wpre{\Cons}(\Zq{q})$ \Comment{the axis of $g$, seen from the input}
    \If{a rotation $\rho$ of $D$ has axis $sA$, $s = \pm 1$, commuting with later axes in $\Axes$}
      \label{line:fold}
      \State add $s\theta$ to the angle of $\rho$ \Comment{fold $g$ into $\rho$}
    \Else
      \State append $g$ to $D$; \ $(\Cons, \Axes) \gets (\Cons, \Axes) \rcomp \abst{g}$
        \Comment{appends $A$ to $\Axes$}
    \EndIf
  \EndIf
\EndFor
\State \Return $D$
\end{algorithmic}
\end{algorithm}

In \cref{fig:overview-fold-before}, the first $\gT$ gate has axis $\Zq{2}$ and goes into $D$. The
Clifford gates then rewrite the tableau, but by the second $\gT$ gate it again has the constraint
$\pmap{\Zq{2}}{\Zq{2}}$ (\cref{fig:overview-fold}), so the second $\gT$ gate also has axis
$\Zq{2}$. No rotation lies between the two, so the second folds into the first, which becomes a
rotation by $\pi/2$: the $\gS$ gate of \cref{fig:overview-fold-after}.

\begin{theorem}[Correctness]
\label[theorem]{thm:algorithm-correct}
For every circuit $C$, \cref{alg:phase-folding} returns a circuit $D \equivp C$.
\end{theorem}

\subsection{Efficient Implementation}
\label{sec:efficient-implementation}

Computing the abstraction is cheap, gate by gate from left to right. Composing with a Clifford
gate of \cref{fig:abstractions} replaces at most two left-hand sides, each by a left-hand side or
a product of two; and a rotation on qubit $q$ adds the axis
$\wpre{\Cons}(\Zq{q}) = \cons{\Cons}{\Zq{q}}$, a left-hand side we already have. Each gate thus takes $O(n)$ time, and a circuit of
$m$ gates $O(mn)$.

The crux is line~\ref{line:fold}, which looks for an earlier rotation whose axis is $\pm A$. A
naive search compares $A$ with every recorded axis, which makes the pass quadratic in the number
of rotations, and costs the most when nothing folds, the common case.

Instead, we hash. We draw a random 128-bit label for each generator in $\Gens$, and hash a Pauli
string $P$ to the xor $h(P)$ of the labels of $\Xq{q}$ for each $\PX$ bit of $P$ and of $\Zq{q}$
for each $\PZ$ bit (a $\PY$ has both), as in Zobrist hashing~\cite{zobrist1970new}. The hash ignores
the phase, and it is linear, $h(PQ) = h(P) \oplus h(Q)$, so we can keep the hash of every
left-hand side of the tableau up to date with one xor per changed left-hand side. The axis
$\cons{\Cons}{\Zq{q}}$ of a rotation is a left-hand side, so its hash is already at hand. A hash
map from hashes to the newest rotation with that hash then finds the candidate $\rho$ of
line~\ref{line:fold} in constant time; the newest suffices, since if an older rotation with the
same axis could absorb $g$, so could the newer one.

The hash never affects correctness: on a hit, we compare the Pauli strings themselves, and check
that the axis of $\rho$ commutes with the later axes, before folding. Two strings that differ other than in phase collide with
probability $2^{-128}$; a collision costs one comparison and, at worst, hides a fold. The
commutation check remains, so in the worst case the pass is still quadratic in the number of
rotations.

%% file: control-flow.tex
In this section, we extend the Pauli abstraction to programs that measure qubits, reset them,
and branch on the outcomes. We abstract measurement and reset (\cref{sec:measure-reset}); define a
join, which drops the transition constraints on which two branches disagree (\cref{sec:join});
abstract conditionals and loops (\cref{sec:programs}); and prove the abstraction sound, which
lets us merge rotations in programs as in circuits (\cref{sec:control-soundness}).

\subsection{Measurement and Reset}
\label{sec:measure-reset}

We start with the two new operations on their own. Measuring a qubit $q$ in the computational
basis gives an outcome $b \in \{0, 1\}$ and projects the state onto that outcome. For each
outcome, the projector is
\[
  \projq{q}{b} = \tfrac{1}{2}\bigl(\Id + (-1)^b\, \Zq{q}\bigr).
\]
So a run of the program that measures $q$ and sees $b$ applies $\projq{q}{b}$. Resetting $q$ to
$\ket{0}$ measures $q$ and then flips it if the outcome was $1$, so a run applies either
$\projq{q}{0}$ or $\Xq{q}\projq{q}{1}$.

Neither operation is unitary, but both are easy to abstract, because they behave like rotations.
Recall from \cref{sec:overview-axes} that a rotation about $A$ leaves alone every Pauli string
that commutes with $A$. The projector $\projq{q}{b}$ is a linear combination of $\Id$ and $\Zq{q}$, just
like a rotation about $\Zq{q}$, so it commutes with every Pauli string that commutes with
$\Zq{q}$. The operator $\Xq{q}\projq{q}{1}$ of a reset commutes with every Pauli string that
commutes with both $\Xq{q}$ and $\Zq{q}$, that is, with every Pauli string that does not touch
$q$. A reset forgets everything about its qubit, both the $\PX$ and the $\PZ$ information. We
record these facts as axes.

\begin{definition}[Abstraction of measurement and reset]
\label[definition]{def:abs-measure-reset}
\[
  \abst{\gMeas{q}} = (\consof{\Id}, \{\Zq{q}\}), \qquad
  \abst{\gReset{q}} = (\consof{\Id}, \{\Xq{q}, \Zq{q}\}).
\]
\end{definition}

\begin{lemma}
\label[lemma]{lem:measure-reset}
For $b \in \{0, 1\}$, $\projq{q}{b} \in \gam(\abst{\gMeas{q}})$. Moreover,
$\projq{q}{0} \in \gam(\abst{\gReset{q}})$ and $\Xq{q}\projq{q}{1} \in \gam(\abst{\gReset{q}})$.
\end{lemma}

That is, each abstraction covers every outcome of its operation. \Cref{sec:programs} uses these
operators as the semantics of measurement and reset.

\begin{example}
\label[example]{ex:abs-measure}
Consider the program $\gH_1 \seq \gMeas{1}$ of \cref{sec:overview-control}. Composing the
abstractions as in \cref{fig:alpha} keeps the tableau of $\gH_1$ and adds the axis
$\wpre{\consof{\gH_1}}(\Zq{1}) = \Xq{1}$. The string $\Zq{1}$ is still tracked, since its preimage $\Xq{1}$ commutes with the axis: on both outcomes, the program maps $\Xq{1}$ to
$\Zq{1}$. The string $\Xq{1}$ is not tracked, since its preimage $\Zq{1}$ anticommutes
with the axis. Had we reset $q_1$ instead, the axes would be $\{\Zq{1}, \Xq{1}\}$, and the
abstraction would track only the Pauli strings that do not touch $q_1$: a reset forgets its qubit
but leaves the others alone.
\end{example}

\subsection{Join}
\label{sec:join}

A conditional runs one of two branches, and the abstraction must cover both. The join keeps every
transition constraint on which the branches agree, drops the others, and collects the axes of
both.

\begin{definition}[Join]
\label[definition]{def:join}
For $\sigma_1 = (\Cons_1, \Axes_1)$ and $\sigma_2 = (\Cons_2, \Axes_2)$,
$\sigma_1 \join \sigma_2 = (\Cons, \Axes_1 \cup \Axes_2)$, where $\Cons$ keeps the constraints of
$\Cons_1$ that $\Cons_2$ shares and drops the others:
\[
  \Cons = \{\, \pmap{\cons{\Cons_1}{W}}{W} \mid
    W \in \dom(\Cons_1) \cap \dom(\Cons_2)
    \text{ and } \cons{\Cons_1}{W} = \cons{\Cons_2}{W} \,\}.
\]
Joining $\TopRel$ with anything gives $\TopRel$.
\end{definition}

\paragraph{Dropped constraints}
After a join, the transition constraints may form a partial tableau (\cref{def:models}). This is
where the general case of \cref{sec:abstractions} matters: a Pauli string whose preimage needs a dropped constraint has none, so it is not tracked, and a drop relaxes the
abstraction just as an axis does. Composition (\cref{fig:alpha}) after a join may likewise drop a
later constraint, or return $\TopRel$ if an axis of the later relation has no preimage.

The join only drops constraints, so every model of $\Cons_1$ is a model of $\Cons$: the join has
a model, so it is an abstract relation.

\begin{lemma}
\label[lemma]{lem:join}
$\gam(\sigma_1) \cup \gam(\sigma_2) \subseteq \gam(\sigma_1 \join \sigma_2)$.
\end{lemma}

So the join over-approximates both branches. A constraint that survives the join holds on both
branches, and a Pauli string whose preimage commutes with the axes of both branches is
left alone on both.

\begin{example}
\label[example]{ex:join}
Consider the program of \cref{sec:overview-control}, which measures $q_1$ and then corrects $q_2$.
Abstracting away its guard, the outcome of the measurement, gives
\[
  \gH_1 \seq \gMeas{1} \seq \choice{\gX_2}{\Id}.
\]
Before the conditional, the abstraction is that of \cref{ex:abs-measure}: the tableau of $\gH_1$
with the axis $\Xq{1}$. The $\kw{if}$ branch composes with $\abst{\gX_2}$, which changes the
constraint $\pmap{\Zq{2}}{\Zq{2}}$ to $\pmap{-\Zq{2}}{\Zq{2}}$; the empty $\kw{else}$ branch changes
nothing. The two branches agree on every constraint except the one on $\Zq{2}$, so the join drops
it:
\[
  \pmap{\Zq{1}}{\Xq{1}}, \qquad \pmap{\Xq{1}}{\Zq{1}}, \qquad
  \pmap{\Xq{2}}{\Xq{2}}, \qquad
  \Axes = \{\Xq{1}\}.
\]
The string $\Xq{2}$ is still tracked: on either branch, the program maps $\Xq{2}$ to $\Xq{2}$. The
string $\Zq{2}$ is not, because its constraint was dropped: its sign depends on the branch.
\end{example}

\subsection{Conditionals and Loops}
\label{sec:programs}

We can now put the pieces together. A program combines gates, measurements, and resets with
sequencing, conditionals, and loops. As in \cref{sec:overview-control}, we abstract away the guards
of conditionals and loops, writing $\ast$ for a guard that may be either true or false. A
conditional without an $\kw{else}$ branch has the identity as its $\kw{else}$ branch.

\begin{definition}[Programs]
\label[definition]{def:programs}
Programs are generated by
\[
  C \;::=\; G \;\mid\; \gRz{q}{\theta} \;\mid\; \gMeas{q} \;\mid\; \gReset{q}
    \;\mid\; C \seq C \;\mid\; \choice{C}{C} \;\mid\; \LoopC{C}.
\]
\end{definition}

These programs are those of a nondeterministic version of the quantum WHILE language~\cite{ying2011floyd}, as
used by \citet[Section~3.3]{amy2025linear}, without procedure calls.

A program denotes the set of operators of its runs. A measurement or reset has one operator per
outcome (\cref{sec:measure-reset}), a conditional runs either branch, and a loop runs its body any
number of times.

\begin{definition}[Semantics of programs]
\label[definition]{def:program-semantics}
The semantics $\psem{C} \subseteq \Ops$ of a program $C$ is
\begin{align*}
  \psem{G} &= \{G\}, \\
  \psem{\gRz{q}{\theta}} &= \{\gRz{q}{\theta}\}, \\
  \psem{\gMeas{q}} &= \{\projq{q}{0},\ \projq{q}{1}\}, \\
  \psem{\gReset{q}} &= \{\projq{q}{0},\ \Xq{q}\projq{q}{1}\}, \\
  \psem{C_1 \seq C_2} &= \{\, K_2 K_1 \mid K_1 \in \psem{C_1},\ K_2 \in \psem{C_2} \,\}, \\
  \psem{\choice{C_1}{C_2}} &= \psem{C_1} \cup \psem{C_2}, \\
  \psem{\LoopC{C}} &= \textstyle\bigcup_{k \geq 0} \psem{C}^k,
\end{align*}
where $\psem{C}^0 = \{\Id\}$ and
$\psem{C}^{k+1} = \{\, K' K \mid K \in \psem{C}^k,\ K' \in \psem{C} \,\}$.
\end{definition}

For a circuit $C$, $\psem{C} = \{\sem{C}\}$. A run that does not terminate contributes no operator.

The abstraction follows the structure of the program. A conditional joins the abstractions of
its two branches. A loop may run its body any number of times, so its abstraction must cover zero, one,
two, and more iterations. We join the abstractions of more and more iterations until the result
stops changing.

\begin{definition}[Abstraction of programs]
\label[definition]{def:abstract-control}
The abstraction of a program extends \cref{def:abstraction} with $\abst{\gMeas{q}}$ and
$\abst{\gReset{q}}$ as in \cref{def:abs-measure-reset}, and
\begin{align*}
  \abst{\choice{C_1}{C_2}} &= \abst{C_1} \join \abst{C_2}, \\
  \abst{\LoopC{C}} &= \sigma_{2n+1},
  \qquad\text{where } \sigma_0 = \abst{\Id} \text{ and }
  \sigma_{i+1} = \sigma_i \join \bigl(\sigma_i \rcomp \abst{C}\bigr).
\end{align*}
\end{definition}

\begin{lemma}
\label[lemma]{lem:loop-stable}
In \cref{def:abstract-control}, $\sigma_i = \sigma_{2n+1}$ for every $i \geq 2n + 1$.
\end{lemma}

Intuitively, the join can only drop constraints, so the constraints of the iterates change
at most $2n$ times. Once the constraints stop changing, the axes stop changing one iteration
later.

\begin{example}
\label[example]{ex:loop}
Consider the program Loop-simple of \citet{amy2025linear}, with its loop guard abstracted away:
\[
  \gT_1 \seq\ \LoopC{\gCX_{1,2}} \seq\ \gT_1\adj.
\]
For the loop, $\sigma_0 = \abst{\Id}$, the tableau of the identity with no axes. One more iteration composes
with $\abst{\gCX_{1,2}}$, which disagrees with the identity on the constraints on $\Xq{1}$ and $\Zq{2}$, so $\sigma_1$
drops these two constraints. Composing $\sigma_1$ with $\abst{\gCX_{1,2}}$ once more
drops no others, so $\sigma_2 = \sigma_1$, and the
iteration has stabilized. Throughout, the constraint $\pmap{\Zq{1}}{\Zq{1}}$ holds, and the loop adds no axes: however many
times the loop runs, it maps $\Zq{1}$ to $\Zq{1}$. So every run of the loop commutes with $\Zq{1}$, and hence
with rotations about $\Zq{1}$: the $\gT_1\adj$ after the loop rotates about the same axis as the
$\gT_1$ before it, and the two rotations cancel.
\end{example}

\subsection{Soundness}
\label{sec:control-soundness}

Finally, the abstraction of a program covers every run of the program.

\begin{theorem}[Soundness for programs]
\label[theorem]{thm:program-soundness}
For every program $C$, $\psem{C} \subseteq \gam(\abst{C})$.
\end{theorem}

In words: every run of the program, whatever its measurement outcomes, whichever branches it
takes, and however many times it runs each loop, lands in the concretization of the program's
abstraction.

\paragraph{Phase folding in programs}
Soundness lets us merge rotations across a program, just as \cref{thm:phase-folding} does across a
circuit.

\begin{corollary}[Phase folding for programs]
\label[corollary]{cor:program-folding}
Let $C$ be a program with $\abst{C} = (\Cons, \Axes)$. If $\wpre{\Cons}(\Zq{q'}) = \pm\Zq{q}$
and $\Zq{q}$ commutes with every commutation constraint $A \in \Axes$, then
\[
  \psem{\gRz{q}{\theta} \seq C \seq \gRz{q'}{\theta'}}
  =
  \psem{\gRz{q}{\theta \pm \theta'} \seq C},
\]
with the same sign.
\end{corollary}

By \cref{thm:program-soundness}, every run $K \in \psem{C}$ is in $\gam(\abst{C})$, so it maps
$\pm\Zq{q}$ to $\Zq{q'}$. A rotation about $\Zq{q'}$ after $K$ is then a rotation about $\Zq{q}$
by $\pm\theta'$ before $K$, and it merges with the first rotation. The two programs have the same
runs, not just up to a global phase. Since the semantics of a program is built from the semantics
of its parts, the merge applies anywhere inside a larger program. In \cref{ex:loop}, the
preimage of $\Zq{1}$ through the loop is $\Zq{1}$ and there are no axes, so the
$\gT_1\adj$ merges into the $\gT_1$, leaving a rotation by $0$, the identity.

%% file: comparison.tex
\begin{figure}[t]
\centering
\begin{tikzpicture}[font=\small]
  \def\L{(-1.4,0) ellipse (3.2 and 1.7)}
  \def\R{(1.4,0) ellipse (3.2 and 1.7)}
  \fill[blue!12] \L;
  \fill[orange!16] \R;
  \begin{scope}\clip \L; \fill[blue!14!orange!30] \R; \end{scope}
  \draw \L; \draw \R;
  \draw[fill=gray!25] (0,-0.55) circle (0.65);
  \node[font=\footnotesize, align=center] at (0,-0.55)
    {Linear\\[1pt]\cite{amy2014polynomial,nam2018automated}};
  \node[font=\footnotesize] at (0,0.55) {$\gT_1 \seq \gH_1 \seq \gZ_1 \seq \gH_1 \seq \gT_1$};
  \node[anchor=south] at (-2.8,1.75) {\textbf{Pauli} (this paper)};
  \node[anchor=south] at (2.8,1.75) {\textbf{Polynomial}~\cite{amy2025linear}};
  \node[font=\footnotesize] at (-3.2,0) {\Cref{fig:overview-fold}};
  \node[font=\footnotesize] at (3.2,0) {$\gT_1 \seq G \seq \gT_1\adj \seq G \seq \gT_1$};
\end{tikzpicture}
\caption{The circuits on which phase folding with each abstraction merges the outer $\gT$ gates.
The Pauli abstraction is strictly more precise than the linear one
(\cref{thm:pauli-refines-linear}) and incomparable to the polynomial ones
(\cref{sec:compare-polynomial}): it merges the $\gT$ gates of \cref{fig:overview-fold}, which
they do not, and at degree $d \geq 2$ they merge those of the compute--use--uncompute circuit,
where $G$ is a relative-phase Toffoli gate, which it does not. On $\gT_1 \seq \gH_1 \seq \gZ_1 \seq \gH_1 \seq \gT_1$,
both merge the $\gT$ gates, since $\gH_1 \seq \gZ_1 \seq \gH_1 \equivp \gX_1$, but the linear abstraction
loses $q_1$ at the first Hadamard gate.}
\label{fig:venn}
\end{figure}
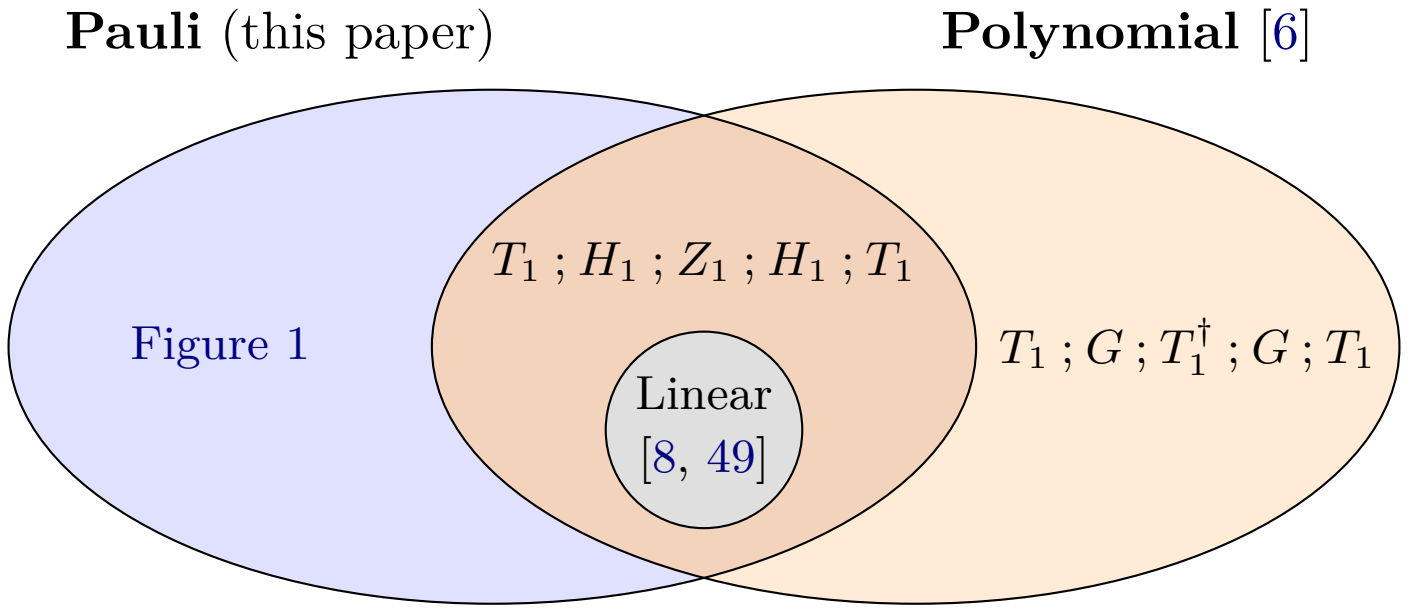

In this section, we compare the power of the Pauli abstraction to other abstractions that have
appeared in the quantum computing literature. In particular, we focus on the linear abstraction
that is often used for phase folding~\cite{amy2014polynomial,nam2018automated},
and on the recently proposed family of nonlinear abstractions of
\citet{amy2025linear}, the polynomial abstractions. We prove that the Pauli abstraction is more precise than the linear
abstraction on every Clifford+$\gT$ circuit (\cref{sec:compare-linear}), and we illustrate, with small
circuits, that it is incomparable to the polynomial abstractions (\cref{sec:compare-polynomial}).
\Cref{fig:venn} summarizes the comparison. \Cref{thm:pauli-refines-linear} and the separations between the abstractions in
\cref{sec:compare-polynomial} are mechanized in Lean~4.

\subsection{Linear Abstractions}
\label{sec:compare-linear}

\paragraph{How the linear abstraction works}
The linear abstraction forgets amplitudes and phases. What remains is a Boolean formula that
describes the transition relation of a circuit on basis states: which input basis states the
circuit can map to which output basis states. The formula relates Boolean variables $\inv{q}$
for the input bits to Boolean variables $\outv{q}$ for the output bits, and gives each output bit
as a parity, that is, an xor of variables.

Let us start with a circuit without Hadamard gates, a single $\gCX$:
\begin{center}
\begin{quantikz}[column sep=0.25cm, row sep={0.75cm,between origins}]
  \lstick{$q_1$} & \ctrl{1} & \\
  \lstick{$q_2$} & \targ{} &
\end{quantikz}
\end{center}
Before the $\gCX$, each output bit equals its input bit, $(\outv{1} = \inv{1}) \wedge
(\outv{2} = \inv{2})$. The $\gCX$ xors the value of its control into its target, so after it, the
formula is
\[
  (\outv{1} = \inv{1}) \wedge (\outv{2} = \inv{1} \oplus \inv{2}).
\]
This formula is the transition relation of the $\gCX$: the gate sends the basis state
$\ket{\inv{1}, \inv{2}}$ to $\ket{\inv{1}, \inv{1} \oplus \inv{2}}$, and nowhere else. An $\gX$ gate
would add $1$ to the value of its qubit. Diagonal gates, such as $\gS$ and $\gT$, change amplitudes
but not basis states, so they leave the formula unchanged. On circuits built from these gates
alone, the formula is exact.

Now add a Hadamard gate before the $\gCX$, which gives the circuit $\gH_1 \seq \gCX_{1,2}$ of
\cref{sec:overview-tableaux}:
\begin{center}
\begin{quantikz}[column sep=0.25cm, row sep={0.75cm,between origins}]
  \lstick{$q_1$} & \gate{\gH} \cut{1} & & \ctrl{1} \cut{2} & & \\
  \lstick{$q_2$} & & & \targ{} & &
\end{quantikz}
\end{center}
A Hadamard gate is different. It maps a basis state to a superposition of both values of its
qubit, whatever the input, so the abstraction replaces the old value with a fresh variable $u_1$,
which may take either value. At the two cuts, the formula is
\[
  \text{cut 1: } (\outv{1} = u_1) \wedge (\outv{2} = \inv{2}), \qquad
  \text{cut 2: } (\outv{1} = u_1) \wedge (\outv{2} = u_1 \oplus \inv{2}).
\]
The fresh variable is existentially quantified: the circuit may map an input basis state to every
output basis state that satisfies the formula for some value of $u_1$. Here, the final formula
entails $\outv{1} \oplus \outv{2} = \inv{2}$: on every transition of the circuit, the xor of the
output bits equals the second input bit. But the formula says nothing about $\outv{1}$ alone,
since the Hadamard gate has severed it from $\inv{1}$.

\paragraph{Hadamard gates throw away information}
The key weakness of the linear abstraction is that it completely throws away information at a
Hadamard gate. Consider the circuit with two Hadamard gates, which is the identity:
\begin{center}
\begin{quantikz}[column sep=0.25cm]
  \lstick{$q_1$} & \gate{\gH} \cut{1} & & \gate{\gH} \cut{2} & &
\end{quantikz}
\end{center}
At cut~1, the formula is $\outv{1} = u_1$, and at cut~2, it is $\outv{1} = u_2$, for a second
fresh variable $u_2$. The final formula relates the output to nothing, so the abstraction allows
every transition: as far as it can tell, the circuit could do anything to the qubit. The second
Hadamard gate undoes the first, but the abstraction cannot tell, because it forgot $\inv{1}$ at
the first one.

\paragraph{The Pauli abstraction does better}
The Pauli abstraction does not throw away anything at a Hadamard gate. At cut~1, its tableau is
$\pmap{\Zq{1}}{\Xq{1}}$ and $\pmap{\Xq{1}}{\Zq{1}}$; at cut~2, it is the tableau of the identity,
$\pmap{\Xq{1}}{\Xq{1}}$ and $\pmap{\Zq{1}}{\Zq{1}}$. So the abstraction is exact: its concretization
contains only the multiples of the identity.

In fact, the Pauli abstraction is always at least as precise as the linear abstraction. We
formalize this property in what follows. To do so, we give the linear abstraction a
concretization over operators, the same setting as \cref{def:concretization}, and show that this
concretization always contains the concretization of the Pauli abstraction.

\paragraph{The linear abstraction, formally}
We write $\inv{q}$ for the input value of qubit $q$, $\outv{q}$ for its current value, and $V_H$
for the fresh variables introduced at Hadamard gates, the \emph{Hadamard variables}, with
$\mathcal{V} = \{\inv{1}, \dots, \inv{n}\} \uplus V_H$. A \emph{parity} over $\mathcal{V}$ is an affine Boolean
expression $c \oplus \bigoplus_{v \in I} v$, with $c \in \{0, 1\}$ and $I \subseteq \mathcal{V}$, and we
write $\Parities(\mathcal{V})$ for the set of parities.

\begin{definition}[Linear abstract states]
\label[definition]{def:linear-state}
A \emph{linear abstract state} is a map $\lst : \{1, \dots, n\} \to \Parities(\mathcal{V})$, which assigns
each qubit the parity it currently carries. Its formula is the conjunction
\[
  \Psi_{\lst} = \bigwedge_{q = 1}^{n} \bigl(\outv{q} = \lst(q)\bigr).
\]
\end{definition}

The abstraction of a circuit starts from $\lst_0(q) = \inv{q}$ and applies the following
transformers, gate by gate; each changes only the parity of the displayed qubit:
\begin{align*}
  \gX_q &:\quad \lst'(q) = \lst(q) \oplus 1, \\
  \gCX_{c,t} &:\quad \lst'(t) = \lst(t) \oplus \lst(c), \\
  \gH_q &:\quad \lst'(q) = u \quad\text{for a fresh } u \in V_H, \\
  \gS_q,\ \gZ_q,\ \gRz{q}{\theta} &:\quad \lst' = \lst.
\end{align*}
We write $\lst_C$ for the linear abstract state of a circuit $C$ over these gates.

\paragraph{A common concretization}
The formula $\Psi_{\lst}$ denotes a relation between input and output basis states, once we
project away the Hadamard variables. To compare the formula with the Pauli abstraction, we lift
the formula to operators: the concretization of $\lst$ is the set of operators whose support lies
in the relation.

\begin{definition}[Support]
\label[definition]{def:support}
The \emph{support} of an operator $K \in \Ops$ is the relation
\[
  \supp(K) = \{\, (s, t) \in \{0,1\}^n \times \{0,1\}^n \mid \bra{t} K \ket{s} \neq 0 \,\}.
\]
\end{definition}

\begin{definition}[Concretization of linear abstract states]
\label[definition]{def:linear-concretization}
\[
  \gamL(\lst) = \{\, K \in \Ops \mid
    \Psi_{\lst}[\inv{q} := s_q,\ \outv{q} := t_q]_{q} \text{ is satisfiable for every }
    (s, t) \in \supp(K) \,\}.
\]
\end{definition}

The linear abstraction is sound, $\sem{C} \in \gamL(\lst_C)$; this is
standard~\cite{amy2025linear}.

\begin{theorem}[Pauli refines linear]
\label[theorem]{thm:pauli-refines-linear}
For every circuit $C$ over the gates $\gH$, $\gS$, $\gX$, $\gZ$, $\gCX$, $\gT$, and $\gT\adj$,
\[
  \gam(\abst{C}) \subseteq \gamL(\lst_C).
\]
The inclusion is strict for $C = \gH_1 \seq \gH_1$.
\end{theorem}

Why does the Pauli abstraction always win? Every relation that the linear abstraction derives
says that the circuit maps some product of $\PZ$ strings to another. Write $\Zq{I}$ for the product of the strings $\Zq{q}$ with $q \in I$.
The relations entailed by $\Psi_{\lst}$ once the Hadamard variables are projected away have the
form $\bigoplus_{q \in I} \outv{q} = c \oplus \bigoplus_{q \in J} \inv{q}$. For an operator $K$,
such a relation holds on the support of $K$ if and only if $K$ maps $(-1)^c \Zq{J}$ to $\Zq{I}$:
the phase that $\Zq{I}$ applies to an output basis state is then always $(-1)^c$ times the phase
that $\Zq{J}$ applies to the corresponding input. The proof shows that whenever the linear
abstraction derives such a relation, the Pauli abstraction tracks $\Zq{I}$ and derives the same
preimage. The converse fails, and not only on $\gH_1 \seq \gH_1$: the Pauli abstraction
also tracks Pauli strings with $\PX$ and $\PY$ factors, which constrain the phases of a circuit
and which no support relation can express.

\subsection{Polynomial Abstractions}
\label{sec:compare-polynomial}

Amy and Lunderville start from the linear abstraction and use the phase of a circuit to recover
some of what Hadamard gates throw away. We summarize their construction~\cite{amy2025linear}, which
builds on the path-sum semantics of circuits~\cite{amy2018verification}. A path sum writes the
action of a circuit on a basis state $\ket{s}$ as a sum over path variables $u$, one per Hadamard
gate:
\[
  \ket{s} \;\mapsto\; \frac{1}{\sqrt{2^{h}}} \sum_{u \in \{0,1\}^{h}}
    e^{i \pi p(s, u)/4}\, \ket{f(s, u)},
\]
where $h$ is the number of Hadamard gates, $f(s, u)$ gives the output bits, and $p(s, u)$ gives the
phase.

\paragraph{Their abstraction of a path sum}
Amy and Lunderville abstract a path sum by its output bits alone, as a polynomial ideal over
$\mathbb{F}_2$ (their Definition~17):
\[
  \exists u.\, \bigl\langle\, \outv{1} \oplus f_1(\inv{}, u),\ \dots,\
    \outv{n} \oplus f_n(\inv{}, u) \,\bigr\rangle,
\]
where the input variables $\inv{q}$ and output variables $\outv{q}$ are as in
\cref{sec:compare-linear}, and the path variables $u$ are eliminated. (They write $X$, $X'$, and
$Y$ for these.) Eliminating $u$ corresponds to projection, so the variety of this ideal is the
set of pairs $(s, f(s, u))$: the input and output basis states that some path connects. By their
Proposition~12, the ideal, together with the field equations $v^2 = v$, contains every polynomial
relation that holds on this set. So, like the linear
abstraction, their abstraction is a transition relation on basis states, the formula
$\exists u.\, \bigwedge_q \outv{q} = f_q(\inv{}, u)$, and its concretization is defined as in
\cref{def:linear-concretization}. For a Clifford+$\gT$ circuit, each output bit $f_q$ is the
parity $\lst_C(q)$ of the linear abstraction, with the path variables as the Hadamard variables.
So abstracting the path sum as it stands gives back the linear abstraction.

\paragraph{Rewriting the path sum first}
The extra precision comes from the phase. Before abstracting, their Algorithm~1 rewrites the path
sum with the rules of their Figure~12, which come from \citet{amy2018verification} and use the phase to eliminate
path variables and so simplify the existential quantification. Rewriting can only make the
abstraction more precise (their Proposition~21). A rewrite may substitute a polynomial for a path
variable, so the output bits become polynomials over $\mathbb{F}_2$ rather than parities, which
is why these abstractions are nonlinear. The abstraction is parameterized by a degree $d$ that
bounds the polynomials a rewrite may substitute.

Neither abstraction refines the other, at any degree $d \geq 1$. We give an example in each
direction.

\paragraph{The polynomial abstraction is more precise}
The Pauli abstraction records the axes of rotations as a set, so it forgets their order and
their angles. For example, $\gT_1 \seq \gH_1 \seq \gT_1 \seq \gH_1$ and
$\gH_1 \seq \gT_1 \seq \gH_1 \seq \gT_1$ have the same abstraction, the tableau of the identity
with axes $\{\Zq{1}, \Xq{1}\}$, even though they are different unitaries. In particular, the Pauli
abstraction cannot see rotations cancel. This matters for a common pattern: compute a value, use it, and uncompute it.
Consider the circuit
\begin{center}
\begin{quantikz}[column sep=0.25cm, row sep={0.6cm,between origins}]
  \lstick{$q_1$} & \gate{\gT} & \gate[3]{G} & \gate{\gT\adj} & \gate[3]{G} & \gate{\gT} & \\
  \lstick{$q_2$} & & & & & & \\
  \lstick{$q_3$} & & & & & &
\end{quantikz}
\end{center}
where
\[
  G = \gH_1 \seq \gT_1\adj \seq \gCX_{3,1} \seq \gT_1 \seq \gCX_{2,1} \seq \gT_1\adj \seq
    \gCX_{3,1} \seq \gT_1 \seq \gH_1
\]
is a relative-phase Toffoli gate~\cite{maslov2016advantages}: up to a relative phase, it computes
$\inv{1} \oplus \inv{2} \inv{3}$ into $q_1$. The $\gT_1\adj$ rotates the computed value, and the second $G$
uncomputes it, so the part of the circuit between the two outer $\gT$ gates is diagonal and maps
$\Zq{1}$ to $\Zq{1}$; the outer $\gT$ gates could merge into an $\gS$ gate.

At degree $d \geq 2$,
two rewrites, one for each $G$, eliminate path variables of their Hadamard gates; the first
substitutes the degree-2 polynomial $\inv{1} \oplus \inv{2} \inv{3}$ for the value that the first $G$
computes. The polynomial abstraction then derives
$\outv{1} = \inv{1}$ for the middle part, and phase folding with it merges the outer $\gT$ gates.
At degree 1, this substitution is not available, and the outer $\gT$ gates do not merge. The
Pauli abstraction does not track $\Zq{1}$ on the middle part $G \seq \gT_1\adj \seq G$: the first rotation of $G$ comes right after its
Hadamard gate, so its axis is $\Xq{1}$, which anticommutes with $\Zq{1}$, and the concretization
contains $\Xq{1}$, which maps $\Zq{1}$ to $-\Zq{1}$.

The smallest circuit we know on which the
polynomial abstraction is more precise at every degree, including $d = 1$, is the identity
$\gH_1 \seq \gT_1 \seq \gT_1\adj \seq \gH_1$: the Pauli abstraction records the axis $\Xq{1}$
for both rotations and does not track $\Zq{1}$, while rewriting reduces the path sum to that of
the identity at every degree $d \geq 1$.

\paragraph{The Pauli abstraction is more precise}
Consider the following Clifford circuit:
\begin{center}
\begin{quantikz}[column sep=0.25cm, row sep={0.75cm,between origins}]
  \lstick{$q_1$} & \ctrl{1} & \gate{\gH} & \targ{} & & \\
  \lstick{$q_2$} & \targ{} & \gate{\gH} & \ctrl{-1} & \gate{\gH} &
\end{quantikz}
\end{center}
The Pauli abstraction of a Clifford circuit is its tableau, which is exact; in particular, the
circuit maps $\Zq{2}$ to $\Zq{2}$. The path sum has three path variables, one per Hadamard gate,
and the output bits are $\outv{1} = u_1 \oplus u_2$ and $\outv{2} = u_3$. Here, rewriting cannot
simplify the path sum, at any degree: each rule of their Figure~12 eliminates a path variable that
does not appear in the output bits, and all three do. Every output is reachable, so the abstraction relates every
input to every output, and its concretization contains $\Xq{2}$, which maps $\Zq{2}$ to
$-\Zq{2}$.

The fault lies with the rewrite rules: a polynomial relation can express what the circuit does,
since its exact relation contains $\outv{2} = \inv{2}$. Indeed, the circuit is equal to $\gH_1$ up to a global
phase, so rewriting fails even on a circuit equivalent to a single Hadamard gate, whereas its
tableau is exactly that of $\gH_1$. Amy and Lunderville note that the rewrite system is complete
for Clifford circuits, citing \citet{vilmart2021structure}; but Vilmart obtains completeness by
enriching the rules of their Figure~12 with further rules. The Pauli
abstraction needs no extra rules, because Clifford gates, Hadamard gates included, lose no
information in a tableau.

The difference carries over to phase folding: putting a $\gT$ gate on
$q_2$ at each end of this circuit gives the circuit of \cref{fig:overview-fold}. Phase folding
with the Pauli abstraction merges its two $\gT$ gates, whereas phase folding with the polynomial
abstraction does not, at any degree.

%% file: evaluation.tex
We implemented the Pauli abstraction in tzap~\cite{albarghouthi2026tzap,albarghouthi2026superopt},
an open-source quantum circuit optimizer written in Rust, and use it for phase folding, as in \cref{alg:phase-folding}, extended to programs as in
\cref{sec:control-flow}. We call the resulting pass PauliAbs. We evaluate it on two questions.

\begin{description}
  \item[RQ1] How precise and how fast is PauliAbs, compared with phase folding based on the
  polynomial abstractions of \citet{amy2025linear} and on the linear abstraction?
  \item[RQ2] Can PauliAbs optimize the same programs with conditionals, loops, and measurements as
  Feynman, the optimizer that implements the polynomial abstractions, and how do the results
  compare?
\end{description}

\subsection{Experimental Setup}
\label{sec:setup}

\paragraph{Benchmarks}
We use three suites, 175 circuits in all.
\emph{Feynman} (42 circuits) is the standard $\gT$-count
suite~\cite{amy2014polynomial} of the Feynman toolkit~\cite{amy2018verification},
with Toffoli gates expanded into Clifford+$\gT$; we exclude two circuits whose Toffoli
gates repeat an operand.
\emph{Cobble} (38) consists of block-encoding circuits from the Cobble
compiler~\cite{yuan2026cobble},
with unsynthesized Z-rotations.
\emph{FTCircuitBench} (95) contains the logical circuits of the FTCircuitBench
suite~\cite{harkness2026ftcircuitbench}, synthesized to
Clifford+$\gT$ with Gridsynth~\cite{ross2016optimal} at precision $10^{-5}$.
Every tool reads the same Clifford+$\gT$ input, with arbitrary Z-rotations where present.
The circuits range from 4 to 768 qubits (median 20), from 23 to 24.7 million gates (median
294{,}000), and from 8 to 9.6 million non-Clifford rotations (median 113{,}000); 56 of them have
more than a million gates.

\paragraph{Baselines}
Our key baseline is state folding, the phase-folding pass of the Feynman
optimizer~\cite{amy2025linear}, built on the polynomial abstractions of
\cref{sec:compare-polynomial}. We write \emph{StateFold($d$)} for it at degree $d$, with
$d = 1$, $2$, and $\infty$ (unbounded).

We found Feynman's implementation excessively slow: within our limits (3 hours, 16\,GB), it finishes only 54, 52,
and 48 of the 175 circuits at $d = 1$, $2$, and $\infty$. We therefore reimplemented state folding
in Rust, in tzap, making the same reductions in the same order. On every
circuit where both finish, the two leave the same rotations, and our port is faster by a
median of $16\times$, $9\times$, and $16\times$ at $d = 1$, $2$, and $\infty$, and by up to
$400\times$. All StateFold($d$) results below use our port.

We also compare against \emph{Linear}, tzap's phase-folding pass~\cite{albarghouthi2026tzap},
which computes the linear abstraction of \cref{sec:compare-linear} in linear time. Each tool runs alone, with no other pass before or after
it.

\paragraph{Machine and metrics}
Each run uses one core of an AMD EPYC 7763, 16\,GB of memory, and a 3-hour limit.
We count non-Clifford rotations: $\gT$ and $\gT\adj$ gates and Z-rotations whose
angle is not a multiple of $\pi/2$. Times are each pass's own running time, as
reported by the optimizer, excluding parsing and output.

\subsection{RQ1: Precision and Speed}
\label{sec:rq1}

\begin{figure*}[t]
  \centering
  \includegraphics[width=\textwidth]{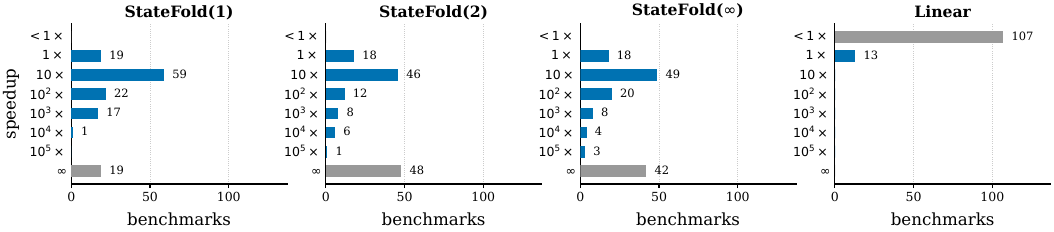}
  \caption{%
    Speedup of PauliAbs over each baseline in pass time, over all three suites,
    one panel per baseline. A bar counts the benchmarks whose speedup falls in
    that order-of-magnitude band. The gray $<\!1\times$ bar counts the
    benchmarks on which the baseline is faster, and $\infty$ those for which it
    produced no circuit within the limits. Benchmarks on which both passes take
    under 10\,ms are omitted.%
  }
  \Description{For each baseline, a horizontal histogram of benchmarks per
  order-of-magnitude band of the speedup of PauliAbs over it.}
  \label{fig:rq1-time}
\end{figure*}

\begin{table}[t]
  \caption{%
    Rotations left by each baseline divided by rotations left by PauliAbs, over all three
    suites; above $1$ means PauliAbs leaves fewer. The columns better, same, and worse count
    benchmarks on which PauliAbs leaves fewer, the same, or more rotations; none counts the benchmarks on which the baseline did not
    finish within the limits. Bold marks the tool that leaves fewer rotations on more benchmarks. The minimum, median, and maximum are over the finished benchmarks.
    StateFold($d$) is our Rust port.%
  }
  \label{tab:rq1-reduction}
  \centering
  \small
  \begin{tabular}{@{}lrrrrrrr@{}}
    \toprule
    & \multicolumn{4}{c}{benchmarks} & \multicolumn{3}{c}{relative reduction} \\
    \cmidrule(lr){2-5} \cmidrule(l){6-8}
    baseline & better & same & worse & none & min & median & max \\
    \midrule
    StateFold(1)   & \textbf{49}  & 98 & 9  & 19 & 0.98 & 1.00 & 1.24 \\
    StateFold(2)   & \textbf{26}  & 93 & 8  & 48 & 0.86 & 1.00 & 1.21 \\
    StateFold($\infty$) & 19 & 91 & \textbf{23} & 42 & 0.72 & 1.00 & 1.21 \\
    Linear         & \textbf{155} & 20 & 0  & 0  & 1.00 & 1.02 & 45.3 \\
    \bottomrule
  \end{tabular}
\end{table}

PauliAbs is comparable in precision to StateFold at a small fraction of its cost, and it dominates
Linear.

\paragraph{Speed}
\Cref{fig:rq1-time} compares running times. On every benchmark in the figure that StateFold finishes,
PauliAbs is faster than StateFold($d$), at every degree: by a median of $40\times$, $37\times$, and
$52\times$ at $d = 1$, $2$, and $\infty$, by at least $10\times$ on over 80\% of these
benchmarks, and by more than four orders of magnitude on a few. StateFold also fails to finish 19, 48, and 42 of
the 175 benchmarks within the limits, many more at $d \geq 2$ than at $d = 1$; on most of these,
it had already run more than four orders of magnitude longer than PauliAbs when it ran out of
time or memory. PauliAbs, in contrast, finishes
every benchmark: it takes a median of 0.06\,s and at most 8.3\,s per benchmark, and a median of
0.7\,s on the circuits with more than a million gates. We spent considerable effort optimizing our port of Feynman's state
folding. The remaining gap between PauliAbs and state folding is algorithmic. State folding
carries the path sum of the whole circuit and rewrites that path sum after every update; storing
the path sum compactly does not change this. PauliAbs only keeps two
Pauli strings per qubit and records an axis per rotation.

Against Linear, the comparison reverses, but the gap is small. The linear abstraction keeps a
single parity per qubit, which tzap represents by a random bitstring, so each gate takes constant
time; PauliAbs instead updates Pauli strings of $2n$ bits and checks commutation before each fold.
Linear is faster on 158 of the 175 benchmarks, by a median of $2.1\times$ and at most
$4.6\times$. In absolute terms, both are fast, with median times of 0.03\,s for Linear and
0.06\,s for PauliAbs. For this factor of two, PauliAbs leaves fewer rotations on 155 of the 175
benchmarks, as we show next.

\paragraph{Precision}
\Cref{tab:rq1-reduction} compares the rotations left. PauliAbs dominates Linear: it never leaves more
rotations, leaves fewer on 155 of the 175 benchmarks, and leaves up to $45\times$ fewer. This
is consistent with \cref{thm:pauli-refines-linear}: Linear forgets a qubit at every Hadamard gate. PauliAbs
and StateFold($d$) are neck and neck, even at unbounded degree. They leave the same number of
rotations on most benchmarks; at unbounded degree, the relative reduction ranges from $0.72$ to
$1.21$, with a median of $1.00$. PauliAbs leaves fewer rotations on some benchmarks and StateFold on others, consistent with the
incomparability of \cref{sec:compare-polynomial}: at unbounded degree, PauliAbs is better on 19 and worse on
23. At lower degrees, PauliAbs is better more often: on 49 benchmarks against StateFold(1), and
worse on only 9.

\subsection{RQ2: Control Flow}
\label{sec:rq2}

\begin{table}[!t]
  \caption{%
    Non-Clifford rotations left (static count) in the control-flow programs of
    \citet{amy2025linear}: the examples from their figures, including the repeat-until-success
    (RUS) circuit~\cite{paetznick2014repeat}; their other micro-benchmarks; and their Grover
    search~\cite{grover1996fast}. $n$ is the number of qubits. Bold marks the fewest rotations
    where the tools differ; OOM means out of memory (16\,GB).%
  }
  \label{tab:rq2}
  \centering
  \small
  \begin{tabular}{@{}lrrrrrr@{}}
    \toprule
    & & & & \multicolumn{3}{c}{StateFold($d$)} \\
    \cmidrule(l){5-7}
    program & $n$ & original & PauliAbs & $d{=}1$ & $d{=}2$ & $d{=}\infty$ \\
    \midrule
    RUS, Toffoli form & 3 & 16 & 10 & \textbf{8} & \textbf{8} & \textbf{8} \\
    RUS, CCZ form & 3 & 16 & 10 & \textbf{8} & \textbf{8} & \textbf{8} \\
    Loop-swap & 2 & 2 & 0 & 0 & 0 & 0 \\
    Loop-nonlinear & 3 & 30 & 14 & \textbf{12} & \textbf{12} & \textbf{12} \\
    \addlinespace
    Loop-simple & 2 & 2 & 0 & 0 & 0 & 0 \\
    Loop-h & 2 & 2 & 0 & 0 & 0 & 0 \\
    If-simple & 2 & 2 & 0 & 0 & 0 & 0 \\
    Loop-nested & 2 & 3 & \textbf{2} & 3 & 3 & 3 \\
    Loop-null & 2 & 4 & \textbf{1} & 2 & 2 & 2 \\
    Reset-simple & 1 & 2 & 1 & 1 & 1 & 1 \\
    \addlinespace
    Grover & 129 & 1\,736 & \textbf{1\,471} & 1\,472 & 1\,472 & OOM \\
    \bottomrule
  \end{tabular}
\end{table}

\paragraph{Programs}
We use the control-flow programs of \citeauthor{amy2025linear}'s
artifact~\cite{amy2025linear}, written in
OpenQASM~3~\cite{cross2022openqasm3}: loops, branches, resets, and measurements, with every branch and loop
condition treated as nondeterministic. Toffoli gates are expanded into
Clifford+$\gT$, and the count is static: a rotation inside a loop counts once.

\paragraph{Configurations}
PauliAbs analyzes programs as in \cref{sec:control-flow}, with two refinements that
\cref{sec:control-flow} does not cover. First, branches and loops keep up to 100 separate
abstract relations before joining them. Second, after a reset or measurement, the qubit is in an
eigenstate of $\PZ$, so a Z-rotation of that qubit before any other gate touches it only adds a
global phase, and PauliAbs removes it. Our Lean development proves the first refinement sound, and proves the merge of
\cref{cor:program-folding} correct with it when its condition holds in every relation kept;
our proofs do not cover the second. StateFold($d$) is our port of Feynman's state folding over
programs, which summarizes each branch and loop body by polynomial relations between its input and
output; the port leaves the same rotations as Feynman's implementation at $d = 2$ and
$d = \infty$.

\paragraph{Results}
PauliAbs handles every program and is never far from StateFold. \Cref{tab:rq2} reports the
results. It matches StateFold on five
of the eleven, leaves fewer rotations on three (Loop-nested, Loop-null, and Grover, on which
StateFold at unbounded degree runs out of memory), and leaves more on three: RUS in both forms
and Loop-nonlinear. These three are small examples from the figures of \citet{amy2025linear},
which showcase their polynomial analysis. As on circuits, each abstraction is better on some
programs and worse on others.

%% file: relatedwork.tex
\paragraph{$\gT$-gate optimization}
In fault-tolerant quantum computing---for example, with the surface
code~\cite{fowler2012surface,litinski2019game}---$\gT$ gates require costly magic-state
protocols~\cite{bravyi2005universal,bravyi2012magic,gidney2024cultivation}, making each logical
$\gT$ gate far more expensive than a Clifford gate, and $\gT$-count optimization is NP-hard in
general~\cite{vandewetering2024hard}. General-purpose optimizers combine rewriting, resynthesis,
and search~\cite{sivarajah2020tket,javadiabhari2024qiskit,amy2020staq,younis2022bqskit,xu2022quartz,xu2023synthesizing,li2024quarl,yang2026quasar,xu2025optimizing,arora2025local,liu2025popqc,duncan2020graph,kissinger2020pyzx,quizx2022},
and phase folding is one of their building blocks.

A number of techniques implement phase folding~\cite{amy2014polynomial,nam2018automated,hietala2021verified}
on top of the linear abstraction: each qubit carries a parity of input variables and fresh
variables introduced at Hadamard gates. The \textsc{queso} optimizer~\cite{xu2023synthesizing}
uses a similar parity analysis to decide when its synthesized rules apply. In prior work, we
computed this abstraction in linear time by propagating random bitstrings in place of symbolic
parities~\cite{albarghouthi2026tzap}, a quantum instance of random
interpretation~\cite{gulwani2003discovering,gulwani2005thesis}; our hashing of axes borrows the
same idea of comparing hashes in place of expressions~\cite{zobrist1970new,gulwani2004gvn}, but
uses it only to propose candidates, so it can never make PauliAbs fold unsoundly.

\citet{amy2025linear} recast phase folding as a relational static analysis, which they extend to
programs with arbitrary classical control flow, and generalize the linear abstraction to
polynomial relations computed from the path-sum semantics of
circuits~\cite{amy2018verification}. Our treatment of control flow follows theirs. The Pauli
abstraction is strictly more precise than the linear abstraction and incomparable to the
polynomial ones (\cref{sec:comparison}), and in our experiments it is a median of 37--52$\times$ faster
than the latter. Other $\gT$-count optimizers go beyond phase folding, at a higher cost: they
resynthesize the phase polynomial of a Hadamard-free
subcircuit~\cite{amy2019tcount,heyfron2019efficient,vandaele2024lower,ruiz2025alphatensor}, or
combine \textsc{zx}-calculus rewriting with phase teleportation~\cite{kissinger2020reducing}.

\paragraph{Pauli-based computation}
\citet{gottesman1998heisenberg} showed that Clifford circuits can be simulated efficiently by
tracking how they conjugate Pauli strings, and \citet{aaronson2004improved} introduced the
tableau representation that simulators such as Stim~\cite{gidney2021stim} still use. Pauli-based
computation~\cite{bravyi2016trading,litinski2019game} builds on this view: it commutes the
Clifford gates of a circuit to the end, rewriting the circuit as a sequence of rotations about
multi-qubit Pauli strings followed by a single Clifford. A body of work optimizes and compiles
circuits in this form, for example by merging rotations about the same Pauli
string~\cite{zhang2019optimizing} or by resynthesizing it, to reduce its Hadamard
count~\cite{vandaele2023optimal} or for a target architecture~\cite{martiel2022architecture}.
PCOAST~\cite{paykin2023pcoast} extends this form to circuits with preparations and measurements,
which it also writes as nodes labeled by Pauli strings. It pushes every Clifford gate into a
single tableau at the end, keeps the other nodes in a graph whose edges order the pairs that do
not commute, merges nodes about the same Pauli string, and resynthesizes a circuit from the
result.

We build on the same idea of commuting Clifford gates past rotations and view it through the lens
of program analysis. In Pauli-based computation, it is a mechanical procedure that rewrites one
circuit into another. We treat it as an abstraction of the circuit's transition relation: a
tableau together with a set of axes, the Pauli strings that the rotations are about, which
over-approximates the transition relation and forgets the order and angles of the rotations. This
view lets us compare the abstraction formally to others (\cref{sec:comparison}), extend it to
programs with control flow (\cref{sec:control-flow}), and use it to optimize the original circuit
in place.

PCOAST is the closest to us. Its tableau stores the same preimages as ours, so the Pauli strings
of its rotations are exactly our axes, and on rotations its merge condition is our fold test: two
rotations about the same axis merge when every rotation between them commutes with that axis.
Like Pauli-based computation, however, PCOAST is an exact representation of the circuit: its
graph keeps the angle of every rotation and the order of every pair of nodes that do not commute.
Ours is an abstraction, which forgets both. This is what lets us join the abstractions of two
branches, and so analyze programs whose control flow depends on measurement outcomes, which
PCOAST does not handle.

\paragraph{Other abstractions}
Abstract interpretation~\cite{cousot1977abstract} has been applied to quantum programs to prove
properties without full simulation. \citet{perdrix2008quantum} and \citet{honda2015analysis}
analyze entanglement, the latter with an abstract domain built from the stabilizer formalism.
\citet{yu2021quantum} abstract the state of a program by a tuple of projections onto subsystems,
and use it to verify assertions about large circuits. Closest to us,
\citet{bichsel2023abstraqt} also build on the stabilizer formalism: Abstraqt writes the state as
a sum of Pauli strings times stabilizer projectors, and over-approximates the summands by a single
abstract summand, so that it can simulate non-Clifford circuits efficiently. Both Abstraqt and the analysis of \citet{yu2021quantum} run the
circuit forward from a fixed initial state $\ket{0^n}$ and abstract the \emph{state} at each
point, to \emph{verify} properties of it. We instead abstract the \emph{transition relation} of
the circuit, over all inputs, as in the relational analyses of \citet{amy2025linear}, and use the
abstraction to drive an \emph{optimization}.

Our preimages play the role of weakest preconditions~\cite{dijkstra1975guarded}, computed
backward through the circuit.
A number of Hoare logics have been developed for quantum programs, several of them built on
weakest preconditions. In most, assertions are quantum predicates (Hermitian operators or
projections) evaluated on density matrices~\cite{dhondt2006quantum,ying2011floyd,zhou2019applied}.
Closer to us, a line of work reasons about programs with stabilizers, that is, Pauli
strings~\cite{rand2021gottesman,sundaram2026hoare,fang2024symbolic,huang2025efficient}. These
works typically start from a symbolic representation of a set of states, such as a stabilizer
state whose phases are symbolic~\cite{fang2024symbolic}, and propagate it through a circuit made
mostly of Clifford gates, as in quantum error correction; \citet{huang2025efficient} verify
error-correcting programs by computing weakest preconditions over stabilizer assertions. These
analyses characterize the states of a program, whereas we use preimages of Pauli
strings to abstract the transition relation of a circuit, over all inputs, and optimize it.

%% file: conclusion.tex
We presented the Pauli abstraction, which over-approximates the transition relation of a circuit
with transition constraints (a Clifford tableau, partial in the presence of control flow) and
commutation constraints (the axes of the rotations it cannot track precisely). The abstraction loses nothing at a Hadamard gate, which makes it strictly
more precise than the linear abstractions behind phase folding, and incomparable to the
polynomial abstractions of \citet{amy2025linear}. It extends to programs with measurements,
conditionals, and loops, and its phase-folding pass, PauliAbs, is comparable in precision to state
folding while running a median of 37--52$\times$ faster, and more than four orders of
magnitude faster on some circuits.

Our abstraction forgets the order and angles of rotations, which is why it misses some of the
optimizations that polynomial abstractions find. It also treats all measurement outcomes and guards
as nondeterministic. Since the two abstractions are incomparable, a natural next step is a reduced
product of the two, which would track transition and commutation constraints alongside a bounded number of polynomial
relations. More broadly, we hope that viewing the Clifford tableau as an abstract domain will
enable other analyses of quantum programs beyond phase folding, such as verifying assertions,
or guiding qubit mapping and scheduling for fault-tolerant architectures.

%% file: appendix.tex
In this appendix, we show that the Pauli abstraction can also verify properties of quantum
circuits and programs. We first explain how to read a property off the abstraction, and then
prove properties of four example circuits, each with non-Clifford gates.

\subsection{Checking Properties}
\label{sec:verify-checks}

Recall what the abstraction tells us. If the abstraction of a program $C$ tracks a Pauli string
$P$, then by \cref{thm:program-soundness}, every run $K$ of $C$ maps the preimage of $P$ to $P$:
\[
  K\, \wpre{\Cons}(P) = P\, K.
\]
This says how $C$ transforms Pauli strings, whatever the input. To say something about the output
state, we combine it with a \emph{precondition}: what we know about the input.

Here is the typical case. An ancilla $a$ that starts in $\ket{0}$ is unchanged by $\Zq{a}$: if
$\ket{\psi}$ is the input, then $\Zq{a}\ket{\psi} = \ket{\psi}$. Now suppose the preimage of $P$ is
$\Zq{a}$. Then
\[
  P K \ket{\psi} = K \Zq{a} \ket{\psi} = K \ket{\psi},
\]
so the output is unchanged by $P$ too. In general, a precondition is a set of Pauli strings that
leave the input unchanged, and we write $\mathcal{S}_{\mathrm{in}}$ for the group they generate. If the preimage of $P$ is in
$\mathcal{S}_{\mathrm{in}}$, the output is unchanged by $P$; if it is in
$-\mathcal{S}_{\mathrm{in}}$, the same argument shows that $P$ flips the sign of the output. This
gives four checks.
\begin{itemize}
  \item \emph{Clean ancilla.} If the abstraction tracks $\Zq{a}$ and its preimage is in
    $\mathcal{S}_{\mathrm{in}}$, the output is unchanged by $\Zq{a}$. Why does this mean that $a$
    ends in $\ket{0}$? Write the output as $\ket{0}_a\ket{\phi_0} + \ket{1}_a\ket{\phi_1}$, where
    $\ket{\phi_0}$ and $\ket{\phi_1}$ are states of the other qubits. The string $\Zq{a}$ flips the
    sign of the second term, so it leaves the output unchanged only if $\ket{\phi_1} = 0$. The
    output is then $\ket{0}_a\ket{\phi_0}$: the ancilla is in $\ket{0}$, and it is not entangled
    with the other qubits.
  \item \emph{Deterministic measurement.} Take the program up to a measurement of $q$. If its
    abstraction tracks $\Zq{q}$ and the preimage is in $\mathcal{S}_{\mathrm{in}}$, the measurement
    always gives $0$; if the preimage is in $-\mathcal{S}_{\mathrm{in}}$, it always gives $1$.
  \item \emph{Untouched qubit.} If the abstraction tracks $\Xq{q}$ and $\Zq{q}$, each with itself as
    preimage, then every run commutes with $\Xq{q}$ and $\Zq{q}$, and so with every operator on $q$.
    So the program does nothing to $q$, whatever its state. This check needs no facts about the
    input.
  \item \emph{Conserved observable.} If the abstraction tracks $P$ with itself as preimage, every run
    commutes with $P$, so the program conserves $P$.
\end{itemize}

\subsection{A Clean Ancilla in a Phase Oracle}
\label{sec:verify-oracle}

A phase oracle often uses an ancilla in the state $\ket{-}$, so that a Toffoli gate onto the
ancilla turns into a phase on the data. Afterwards, the ancilla must return to $\ket{0}$; if it
stays entangled with the data, the algorithm gives wrong results. Consider the circuit
\begin{center}
\begin{quantikz}[column sep=0.25cm, row sep={0.6cm,between origins}]
  \lstick{$q_1$} & & & \ctrl{1} & & & \\
  \lstick{$q_2$} & & & \ctrl{1} & & & \\
  \lstick{$a$} & \gate{\gX} & \gate{\gH} & \targ{} & \gate{\gH} & \gate{\gX} &
\end{quantikz}
\end{center}
where the Toffoli gate is the standard Clifford+$\gT$ circuit with seven $\gT$ and $\gT\adj$ gates:
\begin{multline*}
  \gH_a \seq \gCX_{2,a} \seq \gT_a\adj \seq \gCX_{1,a} \seq \gT_a \seq \gCX_{2,a} \seq \gT_a\adj
  \seq \gCX_{1,a} \seq \gT_2 \seq \gT_a \seq{} \\
  \gH_a \seq \gCX_{1,2} \seq \gT_1 \seq \gT_2\adj \seq \gCX_{1,2}.
\end{multline*}

\paragraph{Property}
For every state of $q_1$ and $q_2$, the ancilla $a$ ends in $\ket{0}$. The
precondition is that the ancilla starts in $\ket{0}$, so the input is unchanged by $\Zq{a}$, and
$\mathcal{S}_{\mathrm{in}}$ contains $\Zq{a}$.

\paragraph{Proof}
The Clifford gates of the circuit cancel, so the tableau is that of the identity and
$\wpre{\Cons}(\Zq{a}) = \Zq{a}$. For the axes, recall that $\gCX$ and $\gX$ gates map products
of $\PZ$ matrices to products of $\PZ$ matrices, up to sign. Before each $\gT$ gate on $a$, the
first outer $\gH_a$ cancels the first $\gH_a$ of the Toffoli gate, so the $\gT$ gate sees only the
$\gX_a$ gate and $\gCX$ gates. The $\gT$ gates on $q_1$ and $q_2$ also see Hadamard gates on $a$,
but their preimages never pick up a factor on $a$, since $a$ is never the control of a $\gCX$
gate. So every axis is a product of $\PZ$ matrices. Up to sign, the axes are
\[
  \Zq{2}\Zq{a}, \quad \Zq{1}\Zq{2}\Zq{a}, \quad \Zq{1}\Zq{a}, \quad \Zq{2}, \quad \Zq{a}, \quad
  \Zq{1}, \quad \Zq{1}\Zq{2}.
\]
The preimage $\Zq{a}$ commutes with all of them, so the abstraction tracks $\Zq{a}$, and its preimage
is in $\mathcal{S}_{\mathrm{in}}$. So the ancilla is clean.

\subsection{A Borrowed Qubit}
\label{sec:verify-borrowed}

A borrowed (or dirty) qubit is one that a circuit uses temporarily but does not own: its state is
unknown, and it may be entangled with other qubits. The circuit must therefore act as the
identity on it. The following circuit uses a borrowed qubit $a$ to compute $t \oplus c$ into $t$,
with a $\gT$ gate on $c$ in the middle and one on $t$ at the end:
\begin{center}
\begin{quantikz}[column sep=0.25cm, row sep={0.6cm,between origins}]
  \lstick{$c$} & \ctrl{1} & \gate{\gT} & & \ctrl{1} & & & \\
  \lstick{$a$} & \targ{} & & \ctrl{1} & \targ{} & \ctrl{1} & & \\
  \lstick{$t$} & & & \targ{} & & \targ{} & \gate{\gT} &
\end{quantikz}
\end{center}

\paragraph{Property}
The circuit acts as the identity on $a$, whatever the state of all three qubits.

\paragraph{Proof}
The four $\gCX$ gates together act as $\gCX_{c,t}$, so the tableau gives
$\wpre{\Cons}(\Xq{a}) = \Xq{a}$ and $\wpre{\Cons}(\Zq{a}) = \Zq{a}$. The first $\gT$ gate comes after
$\gCX_{c,a}$, which leaves $\Zq{c}$ alone, so its axis is $\Zq{c}$; the second comes after all four
$\gCX$ gates, so its axis is $\wpre{\Cons}(\Zq{t}) = \Zq{c}\Zq{t}$. Neither axis touches $a$, so
both $\Xq{a}$ and $\Zq{a}$ are tracked, each with itself as preimage, and the circuit leaves $a$
untouched.

\subsection{A Conserved Parity in a Trotter Step}
\label{sec:verify-trotter}

Simulation circuits must conserve the symmetries of the simulated system. Under the
Jordan--Wigner encoding, the parity of two fermionic modes is the Pauli string $\Zq{1}\Zq{2}$, and
the hopping term $(\Xq{1}\Xq{2} + \Yq{1}\Yq{2})/2$ conserves it. One Trotter step of this term
applies the rotations $\rot{\Xq{1}\Xq{2}}{\theta}$ and then $\rot{\Yq{1}\Yq{2}}{\phi}$, each built from a
change of basis, two $\gCX$ gates, and a Z-rotation:
\begin{center}
\begin{quantikz}[column sep=0.18cm, row sep={0.6cm,between origins}]
  \lstick{$q_1$} & \gate{\gH} & \ctrl{1} & & \ctrl{1} & \gate{\gH} & \gate{\gS\adj} & \gate{\gH}
    & \ctrl{1} & & \ctrl{1} & \gate{\gH} & \gate{\gS} & \\
  \lstick{$q_2$} & \gate{\gH} & \targ{} & \gate{\gRz{}{\theta}} & \targ{} & \gate{\gH} &
    \gate{\gS\adj} & \gate{\gH} & \targ{} & \gate{\gRz{}{\phi}} & \targ{} & \gate{\gH} & \gate{\gS} &
\end{quantikz}
\end{center}

\paragraph{Property}
The circuit conserves $\Zq{1}\Zq{2}$, for every pair of angles $\theta$ and $\phi$.

\paragraph{Proof}
The Clifford gates around each rotation cancel, so the tableau is that of the identity and
$\wpre{\Cons}(\Zq{1}\Zq{2}) = \Zq{1}\Zq{2}$. The first rotation acts on $q_2$ after
$\gH_1 \seq \gH_2 \seq \gCX_{1,2}$, which maps $\Xq{1}\Xq{2}$ to $\Zq{2}$, so its axis is
$\Xq{1}\Xq{2}$; likewise, the axis of the second is $\Yq{1}\Yq{2}$. The string $\Zq{1}\Zq{2}$
commutes with both, so it is tracked with itself as preimage, and the circuit conserves it. The
abstraction forgets the angles, so the proof holds for all of them at once.

\subsection{Syndrome Extraction after a Logical Gate}
\label{sec:verify-syndrome}

Our last example is a program with a measurement and a reset. The data qubits $q_1$ and $q_2$
hold one logical qubit of the two-qubit repetition code, whose stabilizer is $\Zq{1}\Zq{2}$ and
whose logical $\PZ$ is $\Zq{1}$; so a $\gT$ gate on $q_1$ is a logical $\gT$ gate. The program
applies it, and then extracts the syndrome with an ancilla $a$:
\begin{center}
\begin{quantikz}[column sep=0.25cm, row sep={0.6cm,between origins}]
  \lstick{$q_1$} & \gate{\gT} & \ctrl{2} & & & & \\
  \lstick{$q_2$} & & & \ctrl{1} & & & \\
  \lstick{$a$} & & \targ{} & \targ{} & \meter{} & \gate{\gname{reset}} &
\end{quantikz}
\end{center}
that is, $\gT_1 \seq \gCX_{1,a} \seq \gCX_{2,a} \seq \gMeas{a} \seq \gReset{a}$.

\paragraph{Properties}
On every codeword, with $a$ in $\ket{0}$, (1) the measurement always gives $0$, so there is no false
alarm; (2) the output is still a codeword, for every outcome; and (3) the program conserves the
logical $\PZ$.

The precondition has two parts. The ancilla starts in $\ket{0}$, so the input is unchanged by
$\Zq{a}$. The data is a codeword, a superposition of $\ket{00}$ and $\ket{11}$, so the input is also
unchanged by $\Zq{1}\Zq{2}$. So $\mathcal{S}_{\mathrm{in}}$ contains $\Zq{a}$, $\Zq{1}\Zq{2}$, and
their product $\Zq{1}\Zq{2}\Zq{a}$.

\paragraph{Proof}
The two $\gCX$ gates give $\wpre{\Cons}(\Zq{a}) = \Zq{1}\Zq{2}\Zq{a}$ and leave $\Zq{1}$ and
$\Zq{2}$ alone. The axes are $\Zq{1}$ for the $\gT$ gate, $\Zq{1}\Zq{2}\Zq{a}$ for the measurement,
and $\Xq{a}$ and $\Zq{1}\Zq{2}\Zq{a}$ for the reset (\cref{def:abs-measure-reset}).
\begin{enumerate}
  \item Just before the measurement, the only axis is $\Zq{1}$, which commutes with
    $\wpre{\Cons}(\Zq{a}) = \Zq{1}\Zq{2}\Zq{a}$. So $\Zq{a}$ is tracked, and its preimage is in
    $\mathcal{S}_{\mathrm{in}}$: the outcome is always $0$.
  \item The preimage of $\Zq{1}\Zq{2}$ is itself, which commutes with every axis and is in
    $\mathcal{S}_{\mathrm{in}}$. So the output is unchanged by $\Zq{1}\Zq{2}$: it is still a
    codeword.
  \item The preimage of $\Zq{1}$ is itself, which commutes with every axis. So every run
    commutes with the logical $\PZ$.
\end{enumerate}